\documentclass[a4paper,fleqn]{cas-dc}
\usepackage[T1]{fontenc}
\usepackage{comment}
\usepackage{booktabs}
\usepackage{multirow}
\usepackage{tabularx}
\usepackage{array}
\usepackage{threeparttable}
\usepackage{float} 
\renewcommand{\arraystretch}{1.15}
\renewcommand{\arraystretch}{1.15}
\usepackage[numbers]{natbib}
\DeclareMathOperator{\softplus}{softplus}
\usepackage[section]{placeins}
\newcommand{\xt}{\tilde{x}}
\newcommand{\yt}{\tilde{y}}
\newcommand{\tts}{\tilde{t}}
\newcommand{\Dt}{\tilde{D}_0}
\newcommand{\at}{\tilde{a}}
\newcommand{\rt}{\tilde{r}}
\newcommand{\Kt}{\tilde{K}}

\usepackage{algorithm}
\usepackage{siunitx}
\usepackage{subcaption}
\usepackage{tikz}
\usetikzlibrary{arrows.meta}
\usepackage{marginnote}
\usepackage{amsmath}
\usepackage{amssymb}

\usepackage{algpseudocode}
\usepackage{subcaption}
\newcommand{\mrm}[1]{\mathrm{#1}}

\newcommand{\mF}{\mrm{F}}

\DeclareMathOperator{\Span}{span}
\usepackage{xcolor}

\newcommand{\bz}{\mathbf{z}}\newcommand{\bn}{\mathbf{n}}\newcommand{\bB}{\mathbf{B}}
\newtheorem{theorem}{Theorem}

\newtheorem{definition}{Definition}

\newtheorem{Assumption and notation}{Assumptions and notations}
\newdefinition{General assumptions}{General assumptions}
\newtheorem{proof}{Proof}

\newtheorem{Definition and notation}{Definition and notation}
\newproof{pot}{Proof of Proposition \ref{thm}}
\everymath{\displaystyle}
\def\tsc#1{\csdef{#1}{\textsc{\lowercase{#1}}\xspace}}
\tsc{WGM}
\tsc{QE}
\begin{document}
\let\WriteBookmarks\relax
\shorttitle{}
\shortauthors{A. Alassani et~al.}

\title [mode = title]{A Distributed Parameter Identification Approach for Habitat-Modulated Population Dynamics via Physics-Informed Neural Networks}                      
\author[1]{Ashraf Alassani}[
orcid=0009-0007-1516-0882
 ]
\fnmark[1]
\ead{ashraf.alassani@univ-poitiers.fr}
\credit{Conceptualization, Mathematical analysis, Supervision, Writing - review \& editing}
 \affiliation[1]{organization={Université de Poitiers, ISAE-ENSMA Poitiers, LIAS},
            postcode={86073},
           city={Poitiers},
            country={France}}

\author[2,3]{Ayoub Farkane}
[
 orcid=0009-0003-0602-4011
 ]
\fnmark[1]
\cormark[1]
\ead{ayoub.farkane@univ-lorraine.fr}
\credit{Conceptualization, Methodology, Mathematical analysis, Numerical simulations, Writing - original draft}

\affiliation[2]{organization={TICLab, International University of Rabat},
            city={Rabat},
            postcode={11100},
            country={Morocco}}

\affiliation[3]{organization={Université de Lorraine, CNRS, CRAN, F-54000, 54000},
            city={Nancy},
            country={France}
            }


\author[3]{David Lassounon}
[
 orcid=0000-0002-3011-4020
 ]
 \fnmark[1]
\ead{david.lassounon@univ-lorraine.fr}
\credit{Conceptualization, Mathematical analysis, Supervision, Writing - review \& editing} 
\author[1]{Régis Ouvrard}[
orcid=0000-0003-0534-4497
 ]
\fnmark[1]
\ead{regis.ouvrard@univ-poitiers.fr }
\credit{Conceptualization, Mathematical analysis, Supervision, Writing - review \& editing}
\fnmark[1]
 
\author[1]{Thierry Poinot}[
orcid=0000-0003-1533-126X
 ]
\ead{thierry.poinot@univ-poitiers.fr }
\fnmark[1]                  
\fntext[1]{These authors contributed equally to this work.}
\cortext[1]{Corresponding author}
 \begin{abstract}
Identifying distributed-parameter models of population dynamics from sparse, noisy observations is a difficult inverse problem. The unknown coefficients interact with both the spatial structure of the state and the observation process. We study a habitat-modulated reaction--diffusion--advection model with Robin boundary conditions. Diffusivity, advective velocity, growth rate, and carrying capacity depend on a habitat-suitability index. We analyze the qualitative properties of its weak solutions and derive a persistence--extinction criterion. The inverse problem is solved for the reaction--diffusion case. A physics-informed neural network jointly reconstructs the population field and estimates the
habitat-dependent coefficients. An adaptive observation model couples the latent state to single-visit counts, extending the framework to count prediction. We apply it to French Breeding Bird Survey data for the Yellowhammer (\emph{Emberiza citrinella}), a passerine bird in France. The reconstructed field achieves a coefficient of determination of $R^2 = 0.716$ relative to the denoised reference. A diffusion-misfit
profile leaves the diffusivity weakly constrained and favors a reaction-dominated regime. Count prediction is competitive with a Random Forest baseline. This comparison is conditional on habitat and initial-state maps built from the same data source.
\end{abstract}


\maketitle
\section{Introduction}
Biodiversity loss is now widely recognized as one of the major environmental challenges of the twenty-first century. Habitat degradation, climate change,
land-use change, and the intensification of agricultural practices are among the main drivers affecting species distributions, demographic processes, and long-term
population viability \cite{rigal2023farmland,lees2022state,portner2021ipbes}.
Birds are particularly relevant indicators of biodiversity change because they are widely monitored, ecologically diverse, and sensitive to environmental pressures. In Europe, farmland birds have experienced marked declines over recent decades, with agricultural intensification identified as one of the major pressures affecting their population trends 
\cite{rigal2023farmland,jorgensen2016continent}; the Yellowhammer is an emblematic example of this trend. Understanding and predicting such dynamics is therefore essential for
designing effective biodiversity conservation strategies and supporting
environmental management policies
\cite{pereira2024global,leadley2022achieving,leclere2020bending}.

Population dynamics models provide a useful framework for analyzing how ecological processes shape species abundance over time. Classical models based on ordinary
differential equations (ODEs) have been widely used to describe global population trends and to evaluate conservation or agricultural policy scenarios
\cite{bonnaffe2023fast,mouysset2016selection}. However, these models generally neglect population spatial structure and environmental heterogeneity. This limitation is critical because population dynamics are shaped not only by local demographic processes, but also by dispersal,
directional movements, habitat quality, and spatially varying environmental pressures. Partial differential equation (PDE) models offer a mechanistic
framework for representing these processes, since they naturally combine temporal dynamics with spatial heterogeneity through diffusion, advection, and reaction terms \cite{zhang2024phytoplankton,hughes2024partial,CHHAYTLE2023110516,eisaguirre2023informing}.

Despite their relevance, PDE-based models in ecological population modeling remain challenging to use. First, the coefficients governing diffusion, advection, and growth are rarely constant in space and time, as they may depend on habitat quality, climate variables, land-cover composition, and anthropogenic pressures. Second, ecological observations are often sparse, noisy, and irregularly distributed in space and time. This is particularly the case for bird monitoring data, such as those provided by the French Breeding Bird Survey (FBBS), where abundance observations are typically available only at a limited number of sites and with a time resolution of at most annual  \cite{jiguet2012french}. Third, the identification of
distributed-parameter systems governed by PDEs is intrinsically more difficult
than that of low-dimensional dynamical systems, because the parameters interact
with both the spatial structure of the state variable and the observation process
 \cite{Nembot,OUVRARD2019104091,Peacock,Soubeyrand}.

Several recent studies have proposed spatially explicit or parameter-varying modeling approaches to describe bird population dynamics under climate change. In particular, parameter-varying PDE models have been introduced to incorporate environmental heterogeneity through coefficients depending on external covariates
such as land cover, temperature, or habitat suitability
\cite{CHHAYTLE2023110516,OUVRARD2019104091}. These approaches represent an important step towards mechanistic and data-driven biodiversity modeling.
Nevertheless, several limitations remain. Existing models often rely on empirically constructed habitat indices that may lack the regularity required for mathematical analysis or parameter identification. Moreover, the qualitative properties of the resulting parameter-varying models, including positivity, boundedness, stability, and especially their long-term behavior, as well as the influence of boundary conditions, are not always fully understood. In addition, accurately identifying habitat-dependent coefficients from noisy data remains largely an open problem. In parallel, scientific machine learning has advanced rapidly. In particular, Physics-Informed Neural Networks (PINNs) and their biologically informed variants have shown strong potential for solving inverse problems. They are also effective for estimating parameters and identifying governing equations in biological, ecological, and related spatio-temporal systems
\cite{farkane2026mathematical,wang2026response,ahmadi2026physics,ahmadi2024ai,yu2022gradient,chen2021physics,lagergren2020biologically,yazdani2020systems}.
Yet, their application to the joint state reconstruction and parameter identification of habitat-modulated ecological PDEs, with particular emphasis on the identifiability of the recovered coefficients, has received relatively little attention.

The present work connects mechanistic modeling, qualitative analysis, and neural estimation of Yellowhammer population dynamics. We distinguish two empirical objectives: reconstructing a supplied denoised field to study the inverse problem, and predicting raw counts with an adaptive observation model coupled to the physical state. The study domain is mainland France. The observations are single-visit counts from the FBBS over 2002--2024.
The second objective extends the first and is assessed with the benchmark's \footnote{\url{https://github.com/lias-laboratory/yellowhammer-benchmark}} count-level FIT metric and a newly fitted Random Forest (RF) control. Predictive performance alone does not establish physical parameter identifiability or the incremental value of the PDE. Our contributions are as follows:

\begin{itemize}
  \item \textbf{Rigorous qualitative analysis.} Building on habitat-modulated reaction--diffusion--advection models for population dynamics  \cite{CHHAYTLE2023110516,OUVRARD2019104091}, we provide a qualitative analysis of the proposed model with habitat-dependent coefficients $a(H)$, $\mathbf{b}(H)$, $r(H)$, and $K(H)$, subject to Robin boundary conditions. We establish well-posedness, positivity, and boundedness of weak solutions, and prove stability with respect to initial data. In addition, we derive a population persistence--extinction criterion that characterizes the system's long-term behavior. To the best of our knowledge, these properties have not previously been established for this class of parameter-varying models. These results provide a rigorous mathematical and ecological justification for the proposed formulation. 
  \item \textbf{Field-based inverse analysis.} We jointly reconstruct a denoised population field and estimate habitat-dependent coefficients using a PINN. The carrying-capacity scale is anchored, and a diffusion-misfit profile examines the sensitivity of reconstruction to transport. The profile favors a reaction-dominated regime; without a specified likelihood and uncertainty threshold, it does not supply a statistical confidence bound.
  \item \textbf{Adaptive count-prediction extension.} We couple the latent PDE state to a training-only generalized linear model (GLM) offset and an observation-dependent gate with a nonlinear correction. A ten-draw paired comparison with RF reports a small mean advantage in count-level FIT and explicitly distinguishes predictive evaluation from field reconstruction and parameter identification.
  \item \textbf{Ecological reconstruction over the full period.} The fitted field and habitat-response functions summarize spatial heterogeneity and temporal change across the entire 2002--2024 window, reconstructed from a denoised reference that now covers all study years. Their ecological interpretation remains conditional on the supplied reference and habitat information.
\end{itemize}
The rest of the paper is organized as follows. Section~\ref{sec:related} reviews related work relevant to the present study. Section~\ref{sec:model} introduces the habitat-modulated reaction--diffusion--advection model and discusses the ecological interpretation of the habitat-dependent coefficients. Section~\ref{sec:Qualitative} provides the qualitative analysis of the model, establishing well-posedness, positivity, and boundedness of weak solutions, stability with respect to initial data, and a principal-eigenvalue criterion for persistence and extinction. Section~\ref{sec:pinn} presents the physics-informed neural network framework for the associated inverse problem, including the empirical habitat index, non-dimensional formulation, network architecture, and identifiability-aware training strategy. Section~\ref{sec:results} presents and discusses numerical results for the Yellowhammer population in France over 2002--2024, including field reconstruction, estimated habitat responses and parameters, diffusion-misfit profiles, full-period reconstruction, and a separate pilot comparison of raw-count prediction against Random Forest. Finally, Section~\ref{sec:conclusion} concludes the paper and outlines perspectives for future work.
\section{Related Works}\label{sec:related}
\noindent\textbf{\textit{Mechanistic models of spatio-temporal population dynamics:}} Reaction-diffusion-advection equations have long served as the mechanistic framework for describing how populations evolve in space and time, coupling local demographic processes with dispersal and directed movement \cite{zhang2024phytoplankton,hughes2024partial,eisaguirre2023informing}. Classical population models based on ordinary differential equations capture aggregate temporal trends and support policy evaluation \cite{bonnaffe2023fast,mouysset2016selection}, but by construction, they ignore spatial structure and environmental heterogeneity. PDE-based models address this limitation by incorporating spatial dispersal mechanisms. In particular, diffusion captures non-directional movement, random resource search behavior, and dispersal associated with the settlement of juvenile and young-adult individuals \cite{plank2025random,eisaguirre2024rayleigh,Codling}. Advection describes habitat-driven directional movement \cite{chatterjee2024modelling,valle2024bridging,VERGNI2012141}, while a logistic reaction term accounts for resource-limited population growth \cite{webber2024adaptive,sechaud2022home,planillo2024habitat}. A growing body of literature has applied such reaction--diffusion--advection formulations to ecological and biodiversity problems \cite{CHHAYTLE2023110516,OUVRARD2019104091,BURDEOS202670,ZHA2026104617,ZHANG2026109147}, establishing them as a standard framework for spatially explicit population dynamics under global environmental change. 

\noindent \textbf{\textit{Habitat dependence and parameter-varying coefficients:}}
A central modeling choice is how environmental quality enters the governing law. Rather than treating diffusion, growth, and carrying capacity as constants, recent studies let these coefficients vary with an external habitat-suitability index that summarizes land cover, climate, and anthropogenic pressure \cite{ZHANG2025107548,SOUZAOLIVEIRA2025114198}.
The index itself is constructed in various ways, including expert-based scoring
\cite{PANDIT2026103562,Hurtado}, generalized linear and ecological-niche models
\cite{KAVANA2024126760,Ancillotto,Hirano}, and machine-learning approaches
\cite{SAKTI2024e03101,Bourel} and, for the Yellowhammer in particular, from
land-cover and bioclimatic covariates
\cite{Alassani,CHHAYTLE2023110516,OUVRARD2019104091}. Such
parameter-varying formulations are ecologically expressive, but the empirical
indices they rely on are typically irregular, which complicates both the
mathematical analysis of the resulting model and the identification of its
coefficients.

\noindent \textbf{\textit{Identification of distributed-parameter systems:}}
Recovering the coefficients of a PDE from observations is substantially harder than
identifying low-dimensional dynamical systems, because the unknown parameters
interact with the spatial structure of the state and with a sparse, noisy
observation process
\cite{Nembot,Peacock,Soubeyrand}. In ecology, this difficulty is acute: monitoring
programs such as the French Breeding Bird Survey provide only single-visit counts
at scattered sites one sample peryear at most \cite{jiguet2012french}, so the data are
dominated by observation noise and are weakly informative about transport
mechanisms. As a consequence, parameter identifiability, which coefficients of the data can actually determine and how precisely, becomes a primary concern instead of an afterthought. However, it is rarely analyzed directly in ecological PDE identification.

\noindent \textbf{\textit{Physics-informed learning for inverse problems:}}
Scientific machine learning, and PINNs in
particular, has emerged as a flexible framework for solving forward and inverse
PDE problems by embedding the governing equations into the training objective
\cite{raissi2019physics}. PINNs accommodate unknown coefficients as trainable variables and act as physics-based regularizers on noisy, sparse data. They have been applied to parameter estimation and equation discovery in biological, ecological, and related spatio-temporal systems \cite{farkane2026mathematical,ahmadi2026physics,ahmadi2024ai,chen2021physics,lagergren2020biologically,yazdani2020systems}. However, their practical performance is affected by well-documented training pathologies. One key issue is the spectral bias of standard neural networks toward low-frequency components \cite{rahaman2019spectral}, which motivates using random Fourier-feature embeddings to improve high-frequency representation \cite{tancik2020fourier}. In addition, successful training requires a careful balance between data and physics residual terms; improper weighting can drive optimization toward degenerate solutions that satisfy the PDE residual but fail to capture the underlying dynamics \cite{yu2022gradient}.

\noindent\textbf{\textit{Positioning of the present work:}}
These threads remain largely disjoint. On the one hand, mechanistic ecological models provide the governing equations; however, their qualitative properties (well-posedness, positivity, boundedness, stability, and especially long-term behavior) are not always established in the parameter-varying, habitat-modulated setting, and boundary conditions are often addressed only implicitly. Meanwhile, physics-informed identification methods enable the estimation of interpretable parameters from noisy field data. Still, they are rarely combined with rigorous identifiability analyses that distinguish well-determined coefficients from those that are only weakly constrained. The present work bridges these gaps by coupling a rigorous qualitative analysis of a habitat-modulated model with a physics-informed identification framework and applying it to French Breeding Bird Survey data. Weakly identifiable quantities are reported as bounds rather than overconfident point estimates.

\section{Mathematical Modeling}
\label{sec:model}
Recently, mathematical modeling of population dynamics has been extensively investigated  \cite{CHHAYTLE2023110516,OUVRARD2019104091,BURDEOS202670,ZHA2026104617,ZHANG2026109147}.
Such modeling is particularly relevant for understanding the dynamic mechanisms underlying dispersal, growth, and interspecific interactions. It is also useful for assessing how environmental factors affect these dynamics and inform biodiversity management. In this paper, we consider a population dynamics model that describes how global change drivers $H$ (climate change, agricultural intensification, etc.) affect the dispersal, temporal evolution, and growth of a Yellowhammer population in a heterogeneous environment. We consider the following reaction-diffusion-advection equation:
\begin{equation}
\label{q:pde_model}
\begin{cases}
\displaystyle
\frac{\partial u}{\partial t}(t,\mathbf{x})= \nabla\cdot\left(a(H)\nabla u(t,\mathbf{x})\right) - \mathbf{b}(H)\cdot\nabla u(t,\mathbf{x}) \\
\hspace{1.5cm} +~r(H)u(t,\mathbf{x})\left(1-\dfrac{u(t,\mathbf{x})}{K(H)} \right)  \text{ in } \mathcal{Q}_{T}, \\[0.5em]
\displaystyle
(1\!-\!\alpha_{\partial})u(t,\mathbf{x})\!-\! \alpha_{\partial} \left(a(H) \nabla u \cdot \mathbf{n}\right)\!=\! (1-\alpha_{\partial})g  \text{ on } \Sigma_{T}, \\[0.5em]
\displaystyle
u(0,\cdot)=u_{0}(\cdot) \text{ in } \Omega,
\end{cases}
\end{equation}
where $u(t,\mathbf{x})$ represents the population density of the Yellowhammers at time $t$ and position $\mathbf{x}$, $\mathbf{n}$ denotes the outward unit normal vector to the boundary $\partial\Omega$, and $\alpha_{\partial} \in [0,1]$ is a parameter weighting the boundary conditions.
The parameters of \eqref{q:pde_model}, which depend on the habitat quality index $H$, are defined by:
\begin{gather}\label{model:data}
\begin{split}
a(H) &= D_0(1-\alpha H), \\
\mathbf{b}(H) &= (1-H)\vec{\mathbf{w}}, \\
r(H) &= r_{\max}(\beta+(1-\beta)H), \\
K(H) &= K_{\max}(\gamma+(1-\gamma)H).
\end{split}
\end{gather}
In system \eqref{q:pde_model}--\eqref{model:data}, the function $a(H)$ represents the mobility and diffusivity of the Yellowhammer population. The second term on the right-hand side of \eqref{q:pde_model} corresponds to the advection term, which models directed movements induced by habitat heterogeneity through the velocity field $\mathbf{b}(H)$, where $H$ denotes the habitat quality index. The third term represents local population growth, characterized by the intrinsic reproduction rate $r(H)$ and the environmental carrying capacity $K(H)$. 
Let us describe the system \eqref{q:pde_model}--\eqref{model:data}:
\begin{itemize}
    \item \textbf{Habitat quality index:}
The habitat quality index, $H(t,\mathbf{x})$, is designed to quantify the combined effects of climate change and human activities, including, for instance, agricultural intensification or the development of built infrastructure, on the population under study \cite{ZHANG2025107548,SOUZAOLIVEIRA2025114198}.
Regarding the Yellowhammer population, \cite{Alassani,CHHAYTLE2023110516} proposed a construction of the habitat index $H(t, \mathbf{x})\in [0, 1]$ based on land-cover data and bioclimatic variables. The first data source is CORINE Land Cover (CLC) \cite{fick2017worldclim}, which describes land use according to a nomenclature comprising 44 land-cover classes. For each spatial grid cell, the proportion of each land-cover class is computed within a radius of $1.5\,\mathrm{km}$, resulting in 44 habitat variables named $\mathrm{CLC}_{xxx}$. These variables are available for the years 2000, 2006, 2012, and 2018. The second data source is the WorldClim database \cite{buttner2017clc2018}, which provides 19 bioclimatic variables named $\mathrm{Bio}_{x}$ derived from temperature and precipitation data. In \cite{Alassani,CHHAYTLE2023110516}, the index is obtained by fitting a  GLM of abundance on these covariates.

This construction is ecologically satisfactory, but the resulting index is irregular in space and time. It is therefore unsuitable for the analytical treatment of \eqref{q:pde_model}--\eqref{model:data} and for gradient-based identification, both of which require $\nabla H$. We retain the GLM fit and add a spatiotemporal smoothing step (Section~\ref{sec:pinn}). The smoothed index is differentiable, and its gradient is available in closed form.
\item \textbf{Diffusion effect:} The diffusion term describes the random dispersal of individuals in the absence of oriented movement and local reaction. In population ecology, diffusion accounts for non-directional movements, such as local exploration of the environment or random search for resources. In a heterogeneous environment, it is natural to assume that dispersal intensity depends on local habitat quality. 
This dependence has a straightforward ecological interpretation. When $H(t,\mathbf{x}) \to 0$, the environment is unfavorable to the species, and the diffusion coefficient tends to its maximal value $D_0$, reflecting a stronger tendency of individuals to leave this area \cite{smith2023habitat,crone2019faster}. Conversely, when $H(t,\mathbf{x}) \to 1$, the environment becomes favorable, and the diffusion coefficient decreases toward $D_0(1-\alpha)$ with $\alpha\in (0, 1)$, reflecting a lower propensity to disperse \cite{chatterjee2024modelling,dorfman2022guide}. The parameter $\alpha$ therefore measures the relative reduction in diffusion between unfavorable and favorable habitats.

The boundary condition in \eqref{q:pde_model} is of Robin type. It allows different ecological scenarios to be represented through the parameter $\alpha_{\partial}\in[0,1]$, which characterizes the permeability of the boundary $\partial\Omega$ \cite{szojka2024dispersing,savary2024multiple}. When $\alpha_{\partial}=0$, the condition reduces to the non-homogeneous Dirichlet condition $u=g$ on $\partial\Omega$. This corresponds to an open boundary where an external reservoir imposes the local population density \cite{paquet2020we}. Individuals immigrate continuously from the reservoir, so the density is maintained at the prescribed value $g$. At the other extreme, $\alpha_{\partial}=1$ yields the homogeneous Neumann condition $a(H)\nabla u \cdot \mathbf{n}=0$, in which the boundary source $g$ plays no role. The boundary is then impermeable and no individual crosses it. This is the case used in the numerical study of Section~\ref{sec:pinn}. Intermediate values $\alpha_{\partial}\in(0,1)$ interpolate between the two regimes and describe a partially permeable boundary.

\item \textbf{Advection effect:} 
The advection term in \eqref{q:pde_model}--\eqref{model:data} describes the directional movement of the population induced by habitat changes. Many species adjust their movement behavior according to the local properties of their environment \cite{chatterjee2024modelling,valle2024bridging,VERGNI2012141}. 
In \eqref{q:pde_model}--\eqref{model:data}, the directed movement is represented by the velocity field $\mathbf{b}(H)$, where $\vec{\mathbf{w}}$ denotes the directional movement velocity. The vector $\vec{\mathbf{w}}$  defines the preferred direction of motion, while the factor $(1-H)$ modulates the advection intensity based on local habitat quality \cite{dornelas2024movement,ellison2024combining,smith2023habitat}. This formulation is motivated by the observation that in favorable environments, species reduce their displacement, such that $\mathbf{b}(H) \approx \mathbf{0}$. This reflects the tendency of individuals to remain in high-quality areas \cite{chatterjee2024modelling,valle2024bridging}. Conversely, in unfavorable habitats, the velocity approaches $\mathbf{b}(H) \approx \vec{\mathbf{w}}$, prompting individuals to leave the area more rapidly. Thus, the advection term models a directional avoidance response, driving populations from low-quality habitats toward more favorable regions.
\item \textbf{Logistic growth:} The reaction term is intended to represent reproduction mechanisms and population limitation due to the resources available in the environment. To account for environmental heterogeneity, equation \eqref{q:pde_model}--\eqref{model:data} incorporates a habitat-dependent growth rate $r(H)$ and carrying capacity $K(H)$. These functions are characterized by the constants $r_{\max}$, $K_{\max}$, $\beta$, and $\gamma$. Specifically, unfavorable environments are defined by $r(H) \approx \beta r_{\max}$ and $K(H) \approx \gamma K_{\max}$, while favorable media yield $r(H) \approx r_{\max}$ and $K(H) \approx K_{\max}$. Here, $\beta$ and $\gamma$ measure the relative contrast in growth potential and carrying capacity across different habitat qualities.
\end{itemize}
A summary of the types, names, definitions, and dimensions of the variables and parameters introduced in model \eqref{q:pde_model}--\eqref{model:data} is provided in Table \ref{tab:variables_parameters}.
\begin{table*}
\centering
\sffamily
\small

\setlength{\tabcolsep}{4pt}
\renewcommand{\arraystretch}{1.25}

\caption{Variables and parameters of the habitat-modulated model \eqref{q:pde_model}--\eqref{model:data}.}
\label{tab:variables_parameters}

\begin{tabular}{p{0.13\textwidth} p{0.15\textwidth} p{0.47\textwidth} p{0.17\textwidth}}

\hline
\textbf{Type} &
\textbf{Notation} &
\textbf{Definition} &
\textbf{Dimensions} \\
\hline

\textbf{Variables}
& $\mathbf{x}$ 
& spatial position 
& kilometer (km)\\

&
$t$ 
& time 
& year (y)\\

&
$u(t,\mathbf{x})$ 
& Yellowhammer population density 
& km$^{-d}$ \\

\hline
\textbf{Parameter-varying}
& $a(H)$ 
& habitat-dependent diffusion coefficient 
& km$^{2}$ y$^{-1}$ \\
&
$\mathbf{b}(H)$ 
& habitat-dependent advective velocity 
& km y$^{-1}$ \\

&
$r(H)$ 
& habitat-dependent net growth rate 
& y$^{-1}$ \\

&
$K(H)$ 
& habitat-dependent carrying capacity 
& km$^{-d}$ \\

\hline

\textbf{Parameters}
&
$D_0$ 
& diffusion coefficient 
& km$^{2}$ y$^{-1}$ \\

&
$\vec{\mathbf{w}}$ 
& advective velocity toward the attractive location 
& km y$^{-1}$ \\
&
$r_{\mathrm{max}}$ 
& maximum growth rate 
& y$^{-1}$ \\
&
$K_{\mathrm{max}}$ 
& maximum carrying capacity 
& km$^{-d}$ \\
&$\alpha$ 
& relative reduction in diffusion across habitats 
& dimensionless\\
& $\beta$ 
& relative contrast in growth potential across habitats 
& dimensionless \\

&
$\gamma$ 
& relative contrast in carrying capacity across habitats 
& dimensionless \\
&
$\alpha_{\partial}$ 
& permeability of the boundary 
& dimensionless\\
\hline

\end{tabular}
\begin{tablenotes}[flushleft]
\footnotesize
\item[a] $d \in \{1,2,3\}$ is the spatial dimension of the domain $\Omega$.
\end{tablenotes}
\end{table*}
\section{Qualitative Analysis of the Model}
\label{sec:Qualitative}
In this section, we investigate the qualitative properties of problem~\eqref{q:pde_model}--\eqref{model:data} to ensure its mathematical and ecological validity. We establish its well-posedness, including existence, uniqueness, and regularity of solutions, as well as the stability of \eqref{q:pde_model}--\eqref{model:data}. We also prove that the solution is positive and bounded. This latter property allows us to analyze the asymptotic behavior of the system. After introducing the general notation and assumptions, we state and prove the main results of this section.
\begin{General assumptions}
Let $\Omega \subset \mathbb{R}^d$, with $d \in \{1,2,3\}$, be a bounded open domain representing the habitat of the Yellowhammer population, where the boundary $\partial \Omega$ is assumed to be Lipschitz. Let $T$ denote the final time horizon. We define 
$\mathcal{Q}_{T} =: (0, T) \times \Omega,$ $  \Sigma_{T} =: (0, T) \times \partial \Omega.$ The following assumptions are satisfied on the habitat quality function and the model parameters:
\begin{enumerate}[\textbf{(H\arabic*)}]
    \item \textbf{Habitat quality index:} The habitat quality function $H: \mathcal{Q}_{T} \to [0,1]$ such that $H\in L^{\infty}(\mathcal{Q}_T )$.
    \item \textbf{Uniform ellipticity:} The diffusion coefficient satisfies $D_0 > 0$ and $ \alpha\in (0, 1)$ such that
    $$D_{0}\ge a(H)\ge D_0(1 - \alpha), \quad \text{$a.e.$ in } \mathcal{Q}_T.$$
    \item \textbf{Reaction parameters:} The fixed coupling parameters $\beta, \gamma, r_{\max}, K_{\max}$ are non-negative and $\beta, \gamma \in (0, 1)$. This ensures that $r(H)$ and $K(H)$ are non-negative and bounded in $L^{\infty}(\mathcal{Q}_T)$.
    \item \textbf{Advection field:} The vector  $\vec{\mathbf{w}} \in \mathbb{R}^d$ is a fixed constant vector, which implies that the velocity field $\mathbf{b}(H)\in (L^{\infty}(\mathcal{Q}_T))^d$.
    \item \textbf{Boundary and initial data:} The boundary parameter $\alpha_{\partial}\in [0, 1]$ is fixed constant, and the boundary source term $g$ satisfies $g \in L^{\infty}(\Sigma_T)_{+}$. The initial data satisfies $u_0 \in L^{\infty}(\Omega)_{+}$ and 
$0\leq u_0 \le M := \inf_{\mathcal{Q}_T} K(H)$   in $\Omega$.
\end{enumerate}
\end{General assumptions}
\subsection{Existence, Uniqueness and Stability of Solutions}
Before stating our well-posedness result, we clarify the sense in which the solution to \eqref{q:pde_model}--\eqref{model:data} is understood by introducing the following definition.
\begin{definition}[Weak Solution]\label{weak:solution}
A function $u$ is said to be a weak solution to the problem \eqref{q:pde_model}--\eqref{model:data} on $\mathcal{Q}_T$ if it satisfies the following conditions:

\begin{itemize}
    \item {Regularity.} 
    Depending on the boundary parameter $\alpha_{\partial} \in [0,1]$:
    \begin{itemize}
        \item If $\alpha_{\partial} \in (0, 1]$, then $u \in L^2(0, T; H^1(\Omega)) \cap C([0, T]; L^2(\Omega))$ and $\partial_t u \in L^2(0, T; (H^1(\Omega))')$.
        \item If $\alpha_{\partial} = 0$, then $u \in L^2(0, T; H^1(\Omega))$ with $u|_{\Sigma_T} = g$ in the sense of traces, and $\partial_t u \in L^2(0, T; H^{-1}(\Omega))$.
    \end{itemize}

    \item {Variational Formulation.} 
    For $a.e.,$ $t \in (0, T)$, the following identity holds for all test functions $\phi \in V$:
    \begin{gather}\label{weak:formulation}
    \begin{split}
    \left\langle \frac{\partial u}{\partial t}, \phi \right\rangle &+ \int_{\Omega} a(H) \nabla u \cdot \nabla \phi \, d\mathbf{x}\\
    &+\int_{\Omega} \left( \mathbf{b}(H) \cdot \nabla u \right) \phi \, d\mathbf{x} \\
    &- \int_{\partial\Omega} \gamma_{\partial}(u, g) \phi \, d\sigma\\
    &= \int_{\Omega} r(H) u \left( 1 - \frac{u}{K(H)} \right) \phi \, d\mathbf{x},
    \end{split}
    \end{gather}
    where the test space $V$ and the boundary term $\gamma_{\partial}$ are defined as:
    \begin{itemize}
        \item If $\alpha_{\partial} \in (0, 1]$ (Robin or Neumann):\\
        $V := H^1(\Omega)$ and $\gamma_{\partial}(u, g) = \frac{1-\alpha_{\partial}}{\alpha_{\partial}} (u - g)$.
        \item If $\alpha_{\partial} = 0$ (Dirichlet):
        $V := H^1_0(\Omega)$, $\gamma_{\partial}(u, g) = 0$.
    \end{itemize}
    Here, $\langle \cdot, \cdot \rangle$ denotes the duality product between $V'$ and $V$, and $d\sigma$ is the surface measure on $\partial\Omega$.

    \item {Initial Condition.}
    The solution satisfies the initial condition in the following sense:
    $$ u(t, \cdot) \xrightarrow{t \to 0^+} u_0(\cdot) \quad \text{strongly in } L^2(\Omega). $$
\end{itemize} 
\end{definition}
From now on, and throughout this paper, we assume that hypotheses \textbf{(H1)--(H5)} are satisfied, and we denote by $C$ a generic nonnegative constant whose exact value is not important and may vary from line to line or from one estimate to another. The well-posedness of problem \eqref{q:pde_model}--\eqref{model:data} is stated in the following result.
\begin{theorem}[Well-Posedness]
\label{Well-Posedness}
The problem \eqref{q:pde_model}--\eqref{model:data} admits a unique weak solution $u$ in the sense of Definition \ref{weak:solution}. This solution satisfies the following properties:
\begin{enumerate}
    \item \textbf{Regularity:} The solution $u$ satisfies the following:
\begin{equation}
    \begin{split}
 &  u\in C([0, T]; L^{2}(\Omega))\cap L^{2}(0,T;H^{1}(\Omega)),\\
&\partial_t u\in L^{2}(0, T;(H^{1}(\Omega))'),\\
 & u\in L^{3}(\mathcal{Q}_T)
    \end{split}
\end{equation}
such that
\begin{equation}
 \begin{split}
   &  \lVert u\lVert^{}_{L^{\infty}(0, T;L^2(\Omega))}+\lVert u\lVert^{}_{L^{2}(0, T;V)}\leq C \lVert u_0\lVert^{}_{L^{2}(\Omega)},\\
   &    \lVert u\lVert^{}_{L^{3}(\mathcal{Q}_T)}\leq C \lVert u_0\lVert^{\frac{2}{3}}_{L^{2}(\Omega)}.
 \end{split}
 \end{equation}
\item \textbf{Positivity and Boundedness:}
    The solution remains non-negative and uniformly bounded such that:
    \begin{equation}
        0 \le u(t, \mathbf{x}) \le \inf_{_{\mathcal{Q}_T}}K(H) \quad \text{a.e. in } \mathcal{Q}_T,
    \end{equation}
    \item \textbf{Stability:} If $u_1$ and $u_2$ are two weak solutions corresponding to initial data $u_{0,1}$ and $u_{0,2}$ respectively, then:
\begin{equation}\label{stab:est}
\begin{split}
    \|u_1 - u_2\|_{L^{\infty}(0, T; L^2(\Omega))} + \|u_1 - u_2\|_{L^2(0, T; H^1(\Omega))} \\
    \le C \|u_{0,1} - u_{0,2}\|_{L^2(\Omega)}.
    \end{split}
    \end{equation}  
    \end{enumerate}
\end{theorem} 

\begin{proof}
We prove the theorem in four steps. First, we establish the existence of weak solutions to problem~\eqref{q:pde_model}--\eqref{model:data} in the sense of Definition~\ref{weak:solution}. Second, we prove the positivity and boundedness of weak solutions. Third, we establish the uniqueness of the weak solution. Finally, we derive the stability of system~\eqref{q:pde_model}--\eqref{model:data} with respect to the initial data.

Let the bilinear form $\vartheta$ be defined by
 \begin{equation}\label{b:form}
    \begin{split}
     \vartheta(t,u,v):&=\int_{\Omega} a(H(t,\mathbf{x})) \nabla u(t,\mathbf{x}) \cdot \nabla v(t,\mathbf{x}) \, d\mathbf{x}\\
    & +\int_{\Omega} \left( \mathbf{b}(H(t,\mathbf{x})) \cdot \nabla u(t,\mathbf{x}) \right) v(t,\mathbf{x}) \, d\mathbf{x} \\
    &- \int_{\partial\Omega} \gamma_{\partial}(u, g) v(t,\mathbf{x}) \, d\sigma.
    \end{split}
    \end{equation}
For all $u,v\in L^{2}(0,T;V)$ (with $V$ given by \eqref{weak:formulation}), under assumptions \textbf{(H1)}--\textbf{(H5)} and by trace inequality, the mapping $t\in(0,T)\longmapsto \vartheta(t;u,v)$
is measurable. There exists a constant $C>0$, independent of $t,u,v$, such that
\begin{gather*}
|\vartheta(t;u,v)|\leq C\bigl(1+\|u(t,\cdot)\|_{V}\bigr)\|v(t,\cdot)\|_{V}.
\end{gather*}
Indeed, for all $u,v\in V$ and $\alpha_{\partial}>0$, applying Hölder's inequality together with the continuous embedding $V\hookrightarrow L^{2}(\Omega)$ yields
\begin{equation*}
\begin{split}
    |\vartheta(t;u,v)|&\leq D_{0}\lVert u(t,\cdot)\lVert_{V}\lVert v(t,\cdot)\lVert_{V}\\
  &  +\|b(H)\|_{(L^{\infty}(\mathcal{Q}_T))^{d}}\lVert u(t,\cdot)\lVert_{V}\lVert v(t,\cdot)\lVert_{V} \\
   & +\frac{1-\alpha_{\partial}}{\alpha_{\partial}}\lVert u(t,\cdot)\lVert_{V}\lVert v(t,\cdot)\lVert_{V}\\
   &+\frac{1-\alpha_{\partial}}{\alpha_{\partial}}\|g\|_{L^{\infty}(\Sigma)}\|v(t,\cdot)\|_{V}\\
  &\leq C \lVert u(t,\cdot)\lVert_{V}\lVert v(t,\cdot)\lVert_{V} +C\lVert v(t,\cdot)\lVert_{V}.
    \end{split}
\end{equation*}
Integrating over $(0,T)$ and using Young's inequality, we obtain
\begin{equation*}
\begin{split}
    \int^{T}_{0}|\vartheta(t;u,v)|\,dt\leq C\left(1+\lVert u\lVert^{2}_{L^2(0,T;V)}+\lVert v\lVert^{2}_{L^2(0,T;V)}\right).
    \end{split}
\end{equation*}
The estimate for the case where $\alpha_{\partial}=0$ is similar.

Then, the mapping $t\in(0;T)\mapsto \vartheta(t;u,v)\in L^1((0,T))$ and it measurable.
It follows that the forms  $v\in V\mapsto \vartheta(t; u, v)$
$(t\in (0;T)$ and $u\in V)$ is linear and continuous on $V$ and then, there exists a continuous operator $\mF(t)\in \mathcal{L}(V, V')$ such that for all $(u,v)\in  V^2,$ $t\in (0; T ):$
\begin{gather}
\begin{split}
\label{Bt continue}
&\vartheta(t; u, v) = \langle \mF(t)u, v\rangle_{V',V}\\
&\sup_{t\in(0;T)}\lVert \mF(t)\lVert_{\mathcal{L}(V, V')}\leq C.    
\end{split}
\end{gather} 
 \textbf{-- Existence of a weak solution of problem \eqref{q:pde_model}--\eqref{model:data}:}
The existence of weak solutions is established by using the Faedo--Galerkin method \cite{lions1961problemes}, based on the classical well-posedness theory for ODEs. Since the argument is standard, we omit most of the details and only provide the main steps of the proof.
Indeed, since $V$ is a separable Hilbert space, it admits a Hilbertian basis $(e_n)_{n\in\mathbb{N}}$. We can then consider the spaces  $V_{n}=\Span(e_1,...,e_n),$ which are approximations of $V$, in particular $\bigcup_{n}V_{n}$ is dense in $V$.
For all  $w\in V_{n}$ and $a.e.$ $ t\in (0; T )$ we define an approaching problem of \eqref{q:pde_model}--\eqref{model:data}
as follows:
\begin{equation}
\begin{split}
\label{probleme linear aproche}
\begin{array}{|ll}
\mbox{ find $u_n(t,\cdot)\in V_{n}$ }\\
     \dfrac{d }{d t}(u_n(t),w)+\vartheta(t;u_n,w)
  =(f(u_n),w),\\
  f(u_n)= r(H) u_n \left( 1 - \dfrac{u_n}{K(H)} \right)\\
 u_n(0,\mathbf{x})=P_nu_0(\mathbf{x}), 
\end{array}
\end{split}
\end{equation}
where $P_n$ is, e.g., the $L^{2}(\Omega)-projector$ onto $V_{n}$ and the initial data $u_0$ satisfies
$\lVert P_{n}u_0\lVert_{L^2(\Omega)}\leq \lVert u_0\lVert_{L^{2}(\Omega)}$ and $P_{n}u_0 \longrightarrow u_0$ strongly in $L^{2}(\Omega)$ as $n\to \infty.$ The space $V_{n}$ is finite-dimensional; then $u_n$ is a solution of the approximate problem if and only if \eqref{probleme linear aproche} holds for $w=e_1,...,e_n$. The decomposition of $u_n(t, \cdot)$ on the basis $\{e_k\}_{k=0}^n$, followed by its substitution into \eqref{probleme linear aproche}, leads to a well-posed initial value problem for a system of nonlinear ODEs. It follows that the approximate problem \eqref{probleme linear aproche} possesses a unique solution $u_n$ in the space $V_n$.

The convergence of the sequence $(u_n)$ as $n \to \infty$ will now be proven, based on a priori estimates and weak compactness results. Specifically, by taking $w = u_n(t, \cdot) \in V_n$ in \eqref{probleme linear aproche} and using \eqref{b:form}, it follows that:
 \begin{equation}\label{prior:est}
 \begin{split}
    \frac{1}{2}\dfrac{d }{d t}\lVert u_n(t)\lVert^{2}_{L^2(\Omega)}&+\int_{\Omega} a(H)|\nabla{u}_n(t,\mathbf{x})|^2\,d\mathbf{x}\\
    &+\int_{\Omega} \left( \mathbf{b}(H)\cdot \nabla u_n(t,\mathbf{x}) \right)u_n(t,\mathbf{x})\, d\mathbf{x} \\
    &- \int_{\partial\Omega} \gamma_{\partial}(u_n, g) u_n(t,\mathbf{x}) \, d\sigma\\
    &+\int_{\Omega}\dfrac{r(H)}{K(H)}u^{3}_n\,d\mathbf{x}\\
    &=\int_{\Omega}r(H)u_n^2\,d\mathbf{x}.
      \end{split}
 \end{equation}
 We analyze each term of \eqref{prior:est}:
\begin{itemize}
    \item \textbf{Diffusion term:} By the ellipticity assumption \textbf{(H2)}, we have:
    \begin{equation*}
    \int_{\Omega} a(H) |\nabla u_n|^2 \, d\mathbf{x} \geq D_{0}(1-\alpha) \lVert \nabla u_n \rVert_{L^2(\Omega)}^2.     
    \end{equation*}
    \item \textbf{Advection term:} Using Cauchy-Schwarz and Young's inequality, and \textbf{(H4)}, we have ($\forall\epsilon>0$):
    \begin{equation*}
    \begin{split}
         \int_{\Omega}(\mathbf{b}(H) \cdot \nabla u_n) u_n \, d\mathbf{x}&\leq C\|\nabla{u_n}\|_{L^{2}(\Omega)}\|u_n\|_{L^{2}(\Omega)}.\\
         &\leq C_{\epsilon}\|u_n\|^{2}_{L^{2}(\Omega)}+ \epsilon\|\nabla{u_n}\|^{2}_{L^{2}(\Omega)}.
         \end{split}
    \end{equation*}
    \item \textbf{The right-hand side of \eqref{prior:est}:} According to the boundedness of $r(H)$ in \textbf{(H3)}, we have:
    \begin{equation*}
        \begin{split}
        \int_{\Omega} r(H) u_n^2\, d\mathbf{x} \leq C\| u_n\|^{2}_{L^{2}(\Omega)}. 
        \end{split}
    \end{equation*}
    \item \textbf{The boundary term:} Using a trace inequality, assumption \textbf{(H5)} and Young's inequality, we have ($\forall\epsilon>0$):
    \begin{equation*}
        \begin{split}
            \int_{\partial\Omega} \gamma_{\partial}(u_n, g) u_n \, d\sigma & = \dfrac{1-\alpha_{\partial}}{\alpha_{\partial}}\int_{\partial\Omega}(u_n -g)u_n\,d\sigma\\
            & \leq C\lVert u_n\lVert^2_{L^{2}(\partial\Omega)}+ C\lVert u_n\lVert_{L^{1}(\partial\Omega)}\\
            & \leq C(1+\lVert u_n\lVert^2_{L^{2}(\partial\Omega)})\\
            & \leq C\left(1+C_{\epsilon}\|u_n\|^{2}_{L^{2}(\Omega)}+ \epsilon\|\nabla{u_n}\|^{2}_{L^{2}(\Omega)}\right).
        \end{split}
    \end{equation*}
\end{itemize}
By combining and substituting these inequalities into \eqref{prior:est}, we obtain:
 \begin{equation}
 \begin{split}
   \frac{1}{2} \dfrac{d }{d t}\lVert u_n(t)\lVert^{2}_{{L^{2}(\Omega)}}&+D_{0}(1-\alpha)\|\nabla{u}_n\|^2_{L^2(\Omega)}+\int_{\Omega}\dfrac{r(H)}{K(H)}|u_n|^{3}\,d\mathbf{x}\\
    &\leq 2C_{\epsilon}\|u_n\|^{2}_{L^{2}(\Omega)}+ 2\epsilon\|\nabla{u_n}\|^{2}_{L^{2}(\Omega)}+C.
      \end{split}
 \end{equation}
By choosing $\epsilon=D_0 (1-\alpha)/4>0$ and applying Grönwall's Lemma, we conclude that for any $T > 0$:
\begin{equation}
\begin{split}
   \sup_{t \in [0, T]} \lVert u_n(t) \rVert_{L^{2}(\Omega)}^2 & + D_{0}(1-\alpha)\int_0^T \lVert \nabla u_n(s) \rVert_{L^2(\Omega)}^2 \, ds\\
  & +\int^{T}_{0}\int_{\Omega}\dfrac{r(H)}{K(H)}|u_n|^{3}\,d\mathbf{x}\, dt\\
  &\leq C(T,\alpha_{\partial}, g)\lVert P_nu_0\lVert^{2}_{L^2(\Omega)}\\
  &\leq  C \lVert u_0\lVert^{2}_{L^{2}(\Omega)},
   \end{split}
\end{equation}
where $C$ is a constant independent of $n$.

Then, we deduce the following estimates:
 \begin{equation}
\label{estimation a priori}
 \begin{split}
   &  \lVert u_n\lVert^{}_{L^{\infty}(0, T;L^2(\Omega))}\leq C \lVert u_0\lVert^{}_{L^{2}(\Omega)},\\
   &   \lVert u_n\lVert^{}_{L^{2}(0, T;V)}\leq C\lVert u_0\lVert^{}_{L^{2}(\Omega)}, \\
   &    \lVert u_n\lVert^{}_{L^{3}(\mathcal{Q}_T)}\leq C \lVert u_0\lVert^{\frac{2}{3}}_{L^{2}(\Omega)}.
 \end{split}
 \end{equation}
 It follows that
$u_n$ is uniformly bounded in  $L^{\infty}(0,T;L^2(\Omega))\cap L^2(0, T;V)$. Moreover, by \eqref{Bt continue}, we deduce that $\mF(\cdot)u_n$ is uniformly bounded in $L^2(0,T;V)$.

By weak compactness, we can extract from $u_n$ a subsequence, also denoted by $u_n$, such that
\begin{gather}
\label{resume limite faible}
\begin{split}
u_n  \rightharpoonup u \mbox{ in } L^2(0, T ; V)\\
u_n  \rightharpoonup u \mbox{ weakly star in }  L^{\infty}(0, T;L^2(\Omega))\\
\mF(\cdot)u_n \rightharpoonup \mF(\cdot)u \mbox{  in } L^2(0, T ; V' ).
\end{split}
\end{gather}
To pass the limit in problem \eqref{probleme linear aproche}, let us consider a scalar function $\varphi$
continuously differentiable on $[0; T ],$ such that $\varphi(T) = 0.$
Multiplying the system \eqref{probleme linear aproche} by $\varphi$ and integrating with respect to time,
we obtain for all $w\in V_{n}:$
\begin{equation}
\begin{split}
\label{faible v_n}
   -\int^{T}_{0}(u_n,w\frac{d \varphi}{d t})\,d t+\int^{T}_{0} \vartheta(t;u_n(t),\varphi w)\,d t\\
   = \int^{T}_{0}(f(u_n),\varphi w)\,dt +(P_nu_0, \varphi(0)w)_{}.
   \end{split}
\end{equation}
According to \eqref{resume limite faible} and since $u_n \longrightarrow u$ strongly in $L^2(\mathcal{Q}_T)$ then, we can pass the limit in \eqref{faible v_n} and we have that
(since $P_nu_0\longrightarrow u_0$ strongly in $L^2(\Omega)$ as $n\to\infty$): 
\begin{equation}\label{solution v}
\begin{split}
   -\int^{T}_{0}(u,w\frac{d \varphi}{d t})\,d t+\int^{T}_{0} \vartheta(t;u(t),\varphi w)\,d t\\
   = \int^{T}_{0}(f(u),\varphi w)\,dt +(u_0, \varphi(0)w)_{}.
   \end{split}
\end{equation}
Taking $\varphi$ continuously differentiable with a compact support in $[0; T]$, then \eqref{solution v} gives (after adding):
\begin{equation}
\begin{split}\label{limite faible v}
   \dfrac{d }{d t}(u(t),w)+\vartheta(t;u,w)
  =(f(u),w) \quad \forall w\in V_{n},
\end{split}
\end{equation}
in the distribution sense in $(0; T ).$
Since the terms of the system \eqref{solution v} depend continuously and linearly on the function $w\in V_{n},$ then \eqref{limite faible v} remains valid for any function $w\in V$. Then, according to \eqref{Bt continue}, we have in the distribution sense:
\begin{gather*}
\begin{split}
    \frac{\partial  u }{\partial  t}+\mF(t)u
=f(u).
\end{split}
\end{gather*}
We deduce that $\partial_t u\in L^2(0,T;V')$. By \cite[Lemma 6.3]{Belmiloudi2008}, it follows that $u\in C([0,T];L^2(\Omega))$, so that $u(t=0,\cdot)$ is well-defined. Moreover, passing to the limit in $u_n(0)=P_{n}u_0$, we obtain $u(0,\mathbf{x})=u_0(\mathbf{x})$. Furthermore, according to \eqref{Bt continue} again and using the fact that $u\in L^{\infty}(0, T;L^{2}(\Omega))$, we have
\begin{equation*}
\begin{split}
    \left\lVert\frac{\partial u }{\partial t}\right\lVert_{V'}&\leq \lVert \mF(t)u(t)\lVert_{V'}+\lVert f(u)\lVert_{V'}\\
   & \leq C\lVert u(t)\lVert_{V}+C(\lVert u(t)\lVert_{V}+\lVert u(t)\lVert_{L^{2}(\Omega)}\lVert u(t)\lVert_{V})\\
   &\leq C\lVert u(t)\lVert_{V}.
    \end{split}
\end{equation*}
We deduce that
\begin{equation}
   \int^{T}_{0}\left\lVert\frac{\partial  u }{\partial t}\right\lVert^{2}_{V'}\, dt\leq C \int^{T}_{0}\lVert u(t)\lVert^2_{V}\,dt\leq C\lVert u_{0}\lVert^{2}_{L^2(\Omega)},
\end{equation}
and from \eqref{estimation a priori}-\eqref{resume limite faible}, we obtain the following estimates:
\begin{equation}\label{reg:u}
 \begin{split}
   &  \lVert u\lVert^{}_{L^{\infty}(0, T;L^2(\Omega))}+\lVert u\lVert^{}_{L^{2}(0, T;V)}\leq C \lVert u_0\lVert^{}_{L^{2}(\Omega)},\\
   &    \lVert u\lVert^{}_{L^{3}(\mathcal{Q}_T)}\leq C \lVert u_0\lVert^{\frac{2}{3}}_{L^{2}(\Omega)}
 \end{split}
 \end{equation}
 and that $u\in C[0, T]; L^{2}(\Omega))$ and satisfies \eqref{limite faible v}. This concludes the proof of the existence of weak solutions to problem~\eqref{q:pde_model}--\eqref{model:data}. Subsequently, we establish the positivity and boundedness of weak solutions and then prove their uniqueness.\\ 
 \noindent \textbf{-- Positivity and Boundedness: }
 By \textbf{(H5)}, the initial data satisfies $u_0\in L^{\infty}(\Omega)_+$ and $0\leq u_0\leq M$ a.e. in $\Omega$.
\begin{enumerate}
 \item First, we show that if $u_0 \ge 0$ $a.e.$ in $\Omega$, then $u(t,\cdot)\ge 0$ for all $t\in(0,T)$ and $a.e.$ in $\Omega$. According to \eqref{reg:u}, we have $u\in L^{2}(0,T;V)$, hence, by \cite{gilbarg1998elliptic}, the negative part $u^{-}:=\max(-u,0)$ of $u$ satisfies $u^{-}\in L^{2}(0,T;V)$. Taking $u^{-}=\phi$ as a test function in the variational formulation \eqref{weak:formulation} and integrating by parts over $\Omega$ and after rearranging the terms, we obtain, for $a.e.$ $t\in(0,T)$:
\begin{align}
   \hspace*{-1cm}\frac{1}{2}\frac{d  }{d t}\lVert u^{-}\rVert^{2}_{L^{2}(\Omega)} &+\int_{\Omega}a(H)|\nabla{ u^{-}}|^{2}\,d\mathbf{x}
    \nonumber\\&+\dfrac{1-\alpha_\partial}{\alpha_\partial} \int_{\partial\Omega}|u^-|^{2}\, d\sigma
   \nonumber \\
    &+\int_{\Omega}\left( r(H) |u^-|^2+\frac{r(H)}{K(H)}|u^-|^3\right) \, d\mathbf{x}\nonumber\\
    &=\!\int_{\Omega}\! \left( \mathbf{b}(H) \cdot \nabla u^- \right)u^- \, d\mathbf{x} 
    \! \nonumber\\&+\!\frac{1-\alpha_\partial}{\alpha_\partial}\!\! \int_{\partial\Omega}\!\!gu^- \, d\sigma \nonumber
   \end{align}

Since all the terms on the left-hand side are non-negative under assumptions \textbf{(H2--H5)}, then, by using Cauchy-Schwarz and Young's inequality, and a trace inequality, we have: ($\forall\epsilon>0$):
\begin{equation*}
\begin{split}
\frac{1}{2}&\frac{d}{d t}\lVert  u^{-}(t)\rVert^{2}_{L^{2}(\Omega)}+D_{0}(1-\alpha)\|\nabla{u^-}\|^2_{L^2(\Omega)}
\\
&\leq C\lVert\nabla{u^-}\lVert_{L^2(\Omega)}\lVert u^- \lVert_{L^2(\Omega)}+C\lVert g\lVert_{L^2(\partial\Omega)}\lVert u^-\lVert_{L^2(\partial\Omega)}\\
&\leq 2C_{\epsilon}\|u^-\|^{2}_{L^{2}(\Omega)}+ 2\epsilon\|\nabla{u^-}\|^{2}_{L^{2}(\Omega)}+C\lVert g\lVert^{2}_{L^2(\partial\Omega)}
\end{split}
\end{equation*}
Taking $\epsilon=D_0 (1-\alpha)/4$ and according to Grönwall Lemma for all $t\in(0; T)$: 
\begin{gather*}
 \lVert u^{-}\rVert^{2}_{L^{2}(\Omega)} (t)\leq C\lVert  u^{-}_{0}\rVert^{2}_{L^{2}(\Omega)}.
\end{gather*} 
Since $u_0 \ge 0$, we have $u_0^- = 0$. Then, we deduce that $u^- = 0$ and that $u(t,\cdot) \ge 0$ for all $t \in (0; T)$ and $a.e.$ in $\Omega$.
\item We now show that $u(t, \cdot) \leq M$ $a.e.$ in $\Omega$ for all $t \in (0, T)$ with $M:=\inf_{_{\mathcal{Q}_T}}K(H)$. 

Choosing $\phi = (u - M)^+$ as a test function in \eqref{weak:formulation} 
and integrating by parts over $\Omega$, we utilize the decomposition 
$u = (u - M)^+ - (u - M)^- + M$. After rearranging the terms to isolate the 
non-negative ones on the left-hand side of the inequality, we obtain:
\begin{gather*}
\begin{split}
  & \frac{1}{2}\!\frac{d}{d t}\lVert (u\!-\!M)^{+}\rVert^{2}_{L^{2}(\Omega)}\!+\!\!\!\int_{\Omega}\!a(H)|\nabla{(u\!-\!M)^{+}}|^{2}d\mathbf{x}\\
    &+\!\int_{\Omega}\frac{r(H)}{K(H)}\left((u\!-\!M)^{+}\!+\!2M\right)((u\!-\!M)^{+})^{2}\,d\mathbf{x}\\
    & +\dfrac{1-\alpha_\partial}{\alpha_\partial}\int_{\partial\Omega} g(u-M)^{+}\, d\sigma\\
   &\leq\int_{\Omega} \left( \mathbf{b}(H) \cdot \nabla (u-M)^{+} \right)(u-M)^{+} \, d\mathbf{x}\\
   &+\int_{\Omega} r(H) ((u-M)^{+})^{2}\, d\mathbf{x}\\
   &+\!\int_{\Omega}\!\!\big(r(H)M\!-\!\frac{r(H)}{\inf_{\mathcal{Q}_T}K(H)}M^{2}\big)(u\!-\!M)^{+}\, d\mathbf{x}\\
   & +\dfrac{1-\alpha_\partial}{\alpha_\partial}\int_{\partial\Omega}((u-M)^{+})^2+M(u-M)^{+})\, d\sigma.
     \end{split}
\end{gather*}
Since all terms on the left-hand side are non-negative and given that 
$r(H)M -{r(H)M^2}/{\inf_{\mathcal{Q}_T} K(H)} = 0$, we apply \textbf{(H2--H5)} 
along with the Cauchy--Schwarz, Young, and trace inequalities. Following the same approach as in the previous step, we deduce that, according to the Grönwall Lemma ($\forall t\in(0, T)$):
\begin{gather*}
 \lVert ( u- M)^{+}\rVert^{2}_{L^{2}(\Omega)} (t)\leq C\lVert (u_{0}- M)^{+}\rVert^{2}_{L^{2}(\Omega)}.
\end{gather*}
Using the fact that $u_{0}\leq  M,$ we have  $(u_{0}- M)^{+}=0.$
Consequently, $(u-M)^{+} = 0$, which implies $u\leq M$ for all $t\in (0; T )$ and $a.e.$ in $\Omega.$
\end{enumerate}
 This completes the proof of the boundedness and positivity of the weak solutions to problem \eqref{q:pde_model}--\eqref{model:data}.\\
\noindent \textbf{-- Uniqueness of  the weak solution:} We now establish the uniqueness of the solution to problem \eqref{q:pde_model}--\eqref{model:data}. To this end, let $u$ and $v$ be two weak solutions of \eqref{q:pde_model}--\eqref{model:data} and let $w:=u-v$. Then, from \eqref{weak:formulation}, $w$ satisfies the following variational formulation ($\forall\phi\in V$):
 \begin{gather*}\label{w}
    \begin{split}
    \left\langle \frac{\partial w}{\partial t}, \phi \right\rangle &+ \int_{\Omega} a(H) \nabla w \cdot \nabla \phi \, d\mathbf{x}\\
    &+\int_{\Omega} \left( \mathbf{b}(H) \cdot \nabla w \right) \phi \, d\mathbf{x}- \int_{\partial\Omega} \gamma_{\partial}(w, g)\phi \, d\sigma\\
    &= \int_{\Omega}r(H)w \left(1- \frac{u+v}{K(H)}\right) \phi \, d\mathbf{x},
    \end{split}
    \end{gather*}
 Specifically, by taking $\phi = w$ as a test function, utilizing the fact that $u, v \in L^{\infty}(\mathcal{Q}_{T})$, and applying the previously established inequalities along with Gronwall's Lemma, we obtain for all $t \in (0, T)$:
\begin{equation*}
    \|w(t, \cdot)\|_{L^{2}(\Omega)}^{2} \leq C \|w(0, \cdot)\|_{L^{2}(\Omega)}^{2}.
\end{equation*}
Since $w(0, \cdot) = u(0, \cdot) - v(0, \cdot) = 0$, it follows that $w = 0$ for all $t \in (0, T)$ and $a.e.$ in $\Omega$. Consequently, $u = v$, which completes the proof of uniqueness for a weak solution to \eqref{q:pde_model}-\eqref{model:data}.\\
\textbf{-- Stability:} Let $u_1$ and $u_2$ are two weak solutions corresponding to initial data $u_{0,1}$ and $u_{0,2}$ respectively, and let $w_*=u_1 -u_2$. We have $w_*(0,\cdot)=u_{0,1}-u_{0,2}$.

By proceeding exactly as in the existence proof for weak solutions (a priori estimates) and in the uniqueness section, we obtain, after applying Gronwall's Lemma:
\begin{equation*}
\begin{split}
    \|w_*(t,\cdot)\|_{L^{\infty}(0, T; L^2(\Omega))} + \|w_*(t,\cdot)\|_{L^2(0, T; H^1(\Omega))} \\
    \le C \|w_*(0,\cdot)\|_{L^2(\Omega)}.
    \end{split}
    \end{equation*} 
  Replacing $w_* = u_1 - u_2$ and $w_*(0,\cdot) = u_{0,1} - u_{0,2}$, the stability estimate \eqref{stab:est} holds and concludes the proof of Theorem \ref{Well-Posedness}.
\end{proof}
\subsection{Persistence and Extinction Analysis}
The previous results allow us to study the asymptotic behavior of the system \eqref{q:pde_model}--\eqref{model:data} under suitable assumptions, as stated in the following:
\begin{definition}[Persistence-Extinction] (See, \cite{smith2011dynamical}). 
\label{def:persistence_extinction}
Let $u$ be a bounded non-negative weak solution of the problem \eqref{q:pde_model}--\eqref{model:data}.
\begin{itemize}

\item \textbf{Extinction:} 
$u$ is said to go extinct in a long time if
\begin{equation}
\lim_{t\to+\infty}\|u(t,\cdot)\|_{L^\infty(\Omega)}=0.  
\end{equation}
\item \textbf{Persistence:}
$u$ is said to persist if
\begin{equation}
\liminf_{t\to+\infty}\|u(t,\cdot)\|_{L^\infty(\Omega)}>0.
\end{equation}
\end{itemize}
\end{definition}

\begin{theorem}[Extinction-Persistence threshold]
\label{prop:extinction}
Assume that \(\alpha_\partial \in (0,1]\) and that the habitat quality index \(H\) is time-independent, i.e. \(H(t,\mathbf{x}) =: \bar{H}(\mathbf{x})\). Let \(\lambda_1\) denote the principal eigenvalue of the elliptic operator \(\mathcal{A}\) defined by:
\begin{equation}
\label{eq:eigenvalue_problem}
\begin{cases}
\mathcal{A}\phi := -\nabla\cdot\left(a(\bar{H}(\mathbf{x}))\nabla \phi\right) - \mathbf{b}(\bar{H}(\mathbf{x}))\cdot\nabla \phi\\
\quad \qquad- r(\bar{H}(\mathbf{x}))\phi \text{ in } \Omega, \\
(1-\alpha_{\partial})\phi - \alpha_{\partial} \left(a(\bar{H}(\mathbf{x})) \nabla \phi \cdot \mathbf{n}\right) = 0 \text{ on } \partial\Omega.
\end{cases}
\end{equation}
\begin{enumerate}
\item If $\lambda_1 >0$, then all weak solutions of \eqref{q:pde_model}--\eqref{model:data} go extinct.
\item  If $\lambda_1 \leq 0$,  then every weak solution of \eqref{q:pde_model}--\eqref{model:data} persists.
\end{enumerate}
\end{theorem}
\begin{proof}
The proof relies on the parabolic comparison principle and the properties of the principal eigenvalue associated with the operator $\mathcal{A}$.\\
Let $u \in L^{\infty}(\Omega)_{+}$ be the unique weak solution to \eqref{q:pde_model}--\eqref{model:data} corresponding to the initial data $u_{0} \in L^{\infty}(\Omega)_{+}$ according to Theorem \ref{Well-Posedness}. For all $(t, \mathbf{x}) \in \mathcal{Q}_T$, we have:
\begin{equation}
r(\bar{H})u\left(1 - \dfrac{u}{K(\bar H)}\right) \le r(\bar H)u.
\end{equation}
Consequently, $u$ is a sub-solution of the following well-posed linear parabolic problem:
\begin{equation}
\label{eq:linear_comp}
\begin{cases}
\displaystyle \frac{\partial \bar{u}}{\partial t} +\mathcal{A}\bar u= 0  \text{ in } \mathcal{Q}_{T}, \\
(1-\alpha_{\partial})\bar u - \alpha_{\partial} \left(a(\bar{H}(\mathbf{x})) \nabla \bar u \cdot \mathbf{n}\right) = 0 \text{ on } \Sigma_{T}, \\
\bar{u}(0, \mathbf{x}) = u_0(\mathbf{x})  \text{ in } \Omega.
\end{cases}
\end{equation}
By the parabolic comparison principle (see $e.g.$ \cite{lions1961problemes}), we have for all $(t, \mathbf{x}) \in (0, \infty) \times \Omega$ with $T\to \infty$:
\begin{equation}\label{cp1}
 0 \le u(t, \mathbf{x}) \le \bar{u}(t, \mathbf{x}).  
\end{equation}
From the Krein-Rutman Theorem for elliptic operators \cite[chap~3]{gilbarg1998elliptic}, the operator $\mathcal{A}$ defined in \eqref{eq:eigenvalue_problem} admits a unique principal eigenvalue $\lambda_1 \in \mathbb{R}$ associated with a principal eigenfunction $\phi_1 \in C^1(\bar{\Omega})$ such that $\phi_1(\mathbf{x}) > 0$ for all $\mathbf{x} \in \Omega$.
\begin{enumerate}
    \item Suppose that $\lambda_1>0$ and let $w(t,\mathbf{x}) := C e^{-\lambda_1 t} \phi_1(\mathbf{x})$, where $C>0$ is a constant. Substituting $w$ into the linear equation \eqref{eq:linear_comp} and using the fact that $\lambda_1$ is the eigenvalue value corresponding to $\phi_1$, we obtain:
\begin{equation}
\begin{split}
\frac{\partial w}{\partial t} + \mathcal{A}w &= -\lambda_1 C e^{-\lambda_1 t} \phi_1 + C e^{-\lambda_1 t} \mathcal{A}\phi_1\\
&=-\lambda_1 C e^{-\lambda_1 t} \phi_1 + \lambda_1 C e^{-\lambda_1 t} \phi_1 \\
&=0.
\end{split}
\end{equation}
Thus, \(w(t,\mathbf{x})\) is a solution of \eqref{eq:linear_comp}. Since \(\phi_1 > 0\) in \(\Omega\) and satisfies the boundary conditions, and since \(u_0 \in L^{\infty}(\Omega)\), we can choose a constant \(C\) sufficiently large such that $u_0(\mathbf{x}) \le C \phi_1(\mathbf{x}) \text{ for all } \mathbf{x} \in \Omega.$
Therefore, by applying the comparison principle once again and using \eqref{cp1}, we obtain:
\begin{equation}
0 \le u(t, \mathbf{x}) \le \bar{u}(t, \mathbf{x}) \le w(t,\mathbf{x})=C e^{-\lambda_1 t} \phi_1(\mathbf{x}).
\end{equation}
Since $\lambda_1 > 0$, the exponential term $e^{-\lambda_1 t}$ vanishes as $t \to +\infty$. We conclude that:
\begin{equation}
\|u(t, \cdot)\|_{L^{\infty}(\Omega)} \le C e^{-\lambda_1 t} \|\phi_1\|_{L^{\infty}(\Omega)} \xrightarrow{t \to +\infty} 0.
\end{equation}
This completes the proof of the extinction of the population in the sense of Definition \ref{def:persistence_extinction}.
\item We first assume that \(\lambda_1 < 0\). To establish the persistence of solutions to \eqref{q:pde_model}--\eqref{model:data} in this case, we follow the approach of \cite{alfaro2021allee}, which consists of constructing a non-trivial stationary sub-solution of \eqref{q:pde_model}--\eqref{model:data}.

Consider the following elliptic problem:
\begin{equation}
\label{eq:steady_state1}
\begin{cases}
- \nabla \cdot \big( a(\bar{H}) \nabla u^* \big) - \mathbf{b}(\bar{H}) \cdot \nabla u^*\\ \qquad \quad = r(\bar{H}) u^* \left( 1 - \dfrac{u^*}{K(\bar{H})} \right)  \text{ in } \Omega, \\[1.5em]
(1 - \alpha_{\partial}) u^* - \alpha_{\partial} \big( a(\bar{H}) \nabla u^* \cdot \mathbf{n} \big) = 0  \text{ on } \partial\Omega.
\end{cases}
\end{equation}
There exists a unique positive solution $v \in L^{\infty}(\Omega)_{+}$ to the boundary value problem \eqref{eq:steady_state1}. Indeed, the proof is based on the method of sub and upper solutions for \eqref{eq:steady_state1}.

\textbf{Step 1: Construction of a sub-solution.}
Let $(\lambda_1, \phi_1)$ be the principal eigenpair of the operator $\mathcal{A}$ defined in \eqref{eq:eigenvalue_problem}, with $\phi_1 > 0$ in $\Omega$ and $\phi_1\in C^{0}(\bar\Omega)$. We define a candidate sub-solution $\underline{u}(\mathbf{x}) := \varepsilon \phi_1(\mathbf{x})$ for $\varepsilon > 0$. 
By applying the operator of the steady-state equation to $\underline{u}$:
\begin{equation}
\begin{split}
\mathcal{A}\underline{u} +\frac{r(\bar H)}{K(\bar H)}\underline{u}^2 &= \varepsilon \mathcal{A}\phi_1 +\varepsilon^2 \frac{r(\bar H)}{K(\bar H)}\phi_1^2 \\
&= \varepsilon \lambda_1 \phi_1 + \varepsilon^2 \frac{r(\bar H)}{K(\bar H)}\phi_1^2\\
&=\varepsilon \phi_1 \left( \lambda_1 + \varepsilon \frac{r(\bar H)}{K(\bar H)}\phi_1\right).
\end{split}
\end{equation}
Since $\lambda_1 < 0$ and all other parameters $r, K$, and $\phi_1$ are bounded, we can choose $\varepsilon > 0$ such that:
\begin{equation}
\label{ayb}
\lambda_1 + \varepsilon \frac{r(\bar H)\phi_1}{K(\bar H)} \le \frac{\lambda_1}{2} < 0, \quad \forall \mathbf{x} \in \Omega.
\end{equation}
In addition, since $\phi_1$ satisfies the boundary conditions of \eqref{eq:eigenvalue_problem}, then $\underline{u}=\varepsilon\phi_1$ is a positive sub-solution of \eqref{eq:steady_state1}.

\textbf{Step 2: Construction of an upper solution.} 
Let $\bar{u}:= M$ be a constant. Substituting this choice into \eqref{eq:steady_state1} gives:
\begin{equation}
\begin{split}
0=r(\bar H) M \left(1 - \frac{M}{K(\bar H)}\right).
\end{split}
\end{equation}
By choosing $M= \| K(\bar H)\|_{L^{\infty}(\Omega)}$, we ensure that $(1 - M/K(\bar H)) \le 0$, which implies $-r(\bar H) M (1 - M/K(\bar H)) \ge 0$. Thus, $\bar{u} = M>0$ is a upper solution for \eqref{eq:steady_state1}.

\textbf{Step 3: Conclusion.}
By combining Steps~1 and~2, and applying the maximum principle result from \cite[Theorem~2.2]{pao2012nonlinear}, we conclude that problem \eqref{eq:steady_state1} admits at least one solution \(u^* \in L^{\infty}(\Omega)\) satisfying 
\begin{gather}\label{u:star}
 0< \varepsilon\phi_{1}=\underline{u} \leq u^* \leq \bar{u}=M.  
\end{gather}
The uniqueness of the positive steady state $u^*$ follows from the fact that the map $u \mapsto r(\bar H)(1-u/K(\bar H))$ is strictly decreasing for $u > 0$ and \cite[Theorem~3.1]{pao2012nonlinear}.

\textbf{Persistence:}
Since $u_0 \in L^{\infty}(\Omega)_+$ with $u_0 \not\equiv 0$, according to Theorem \ref{Well-Posedness}, we have $u(t,\mathbf{x}) > 0 \text{ in } \Omega$,  for every $t>0$ and $u(t, \cdot) \in L^{\infty}(\Omega)$. According to \eqref{u:star}, $u^* \in L^{\infty}(\Omega)_+$ satisfies $0 < \underline{u} \leq u^* \leq M$ a.e.\ in $\Omega$, one can choose
\begin{equation}
\label{u0:eps1}
\varepsilon_0 := \frac{\|u_{0}\|_{L^{\infty}(\Omega)}}{\|u^*\|_{L^{\infty}(\Omega)}} > 0,
\end{equation}
such that
\begin{equation}\label{u0:eps2}
u(0, \mathbf{x})=u_{0}(\mathbf{x})\geq \varepsilon_0\, u^*(\mathbf{x}) \quad \text{a.e.\ in } \Omega.
\end{equation}
Furthermore, by combining \eqref{u0:eps1},\eqref{u0:eps2},\eqref{eq:steady_state1} and since $\partial_{t}u^*=0$, then the function $\varepsilon_0\, u^*$ is a stationary sub-solution of \eqref{q:pde_model}-\eqref{model:data}.  Thus, 
applying the parabolic comparison principle to $u$ and $\varepsilon_0 u^*$, we obtain
\begin{equation}
u(t, \mathbf{x}) \geq \varepsilon_0\, u^*(\mathbf{x}) > 0 \quad \text{a.e.\ in } \Omega, \quad \forall\, t \geq 0.
\end{equation}
In particular,
\begin{equation}
\liminf_{t \to +\infty} \|u(t, \cdot)\|_{L^{\infty}(\Omega)}
\geq
\varepsilon_0\, \|u^*\|_{L^{\infty}(\Omega)} > 0.
\end{equation}
\textbf{Case: $\lambda_1=0.$} In the critical case $\lambda_1=0$, the sub-solution argument above does not apply, since the strict inequality \eqref{ayb} fails. Persistence in this case requires a more refined analysis; see \cite[Chap.~4, p.~87]{smith2011dynamical} for the relevant persistence theory. We omit the details for brevity.

This completes the proof of Theorem~\ref{prop:extinction}.
\end{enumerate}
\end{proof}

\section{Physics-Informed Neural Network Framework}\label{sec:pinn}
This section develops the numerical approach used to connect the ecological
model to available observations. A  PINN
represents the unknown population field by a differentiable neural function;
its parameters are adjusted using both observations and a penalty for violating
the governing partial differential equation. Physical coefficients can be
optimized alongside the network weights, turning field reconstruction into a
parameter-identification problem.

We consider two related but distinct experiments. The first reconstructs the
supplied denoised gridded field $u_{\mathrm{GLM}}$ over 2002--2024 and estimates
the habitat-dependent coefficients of a reduced reaction--diffusion model. Its
direct supervision is the denoised field, not the original individual bird
counts. The second predicts the raw sampled counts $y_i$ using a separate
latent PINN field, a Poisson GLM fitted on the training counts, and an adaptive
observation network. The two experiments therefore have different targets,
losses, and evaluation procedures; they are not two evaluations of the same
trained network.

Section~\ref{sec:habitat} specifies the reduced model, the fixed habitat
construction, and the numerical scales. The next subsection defines the neural
representation and each loss used in field reconstruction
Section~\ref{sec:identif} describes training and coefficient sensitivity.
Sections~\ref{sec:hybrid_count} and~\ref{sec:hybrid_training} then introduce
the raw-count observation model and its comparison protocol.

  The FIT score is defined as follows. For the validation subset $\mathcal V$ with
targets $z_i$, predictions $\widehat z_i$, and target mean $\bar z_{\mathcal V}$,
\begin{equation}\label{eq:benchmark_fit}
\operatorname{FIT}=100\left(1-\sqrt{
 \frac{\sum_{i\in\mathcal V}(z_i-\widehat z_i)^2}
      {\sum_{i\in\mathcal V}(z_i-\bar z_{\mathcal V})^2}}\right).
\end{equation}
A perfect prediction scores $100$; prediction by the validation mean scores
$0$; a less accurate prediction scores below $0$. On identical targets and
subset, FIT and the coefficient of determination satisfy
$\operatorname{FIT}=100(1-\sqrt{1-R^2})$.

The pair $(z_i,\widehat z_i)$ is experiment-specific, so the two scores measure
different things and are not interchangeable. Each of these variables is defined in the results (see Tables~\ref{tab:val} and~\ref{tab:hybrid_rf_pilot}).

\subsection{Reduced Model, Habitat, and Scaling}
\label{sec:habitat}\label{sec:nondim}
We begin with the mechanistic model used inside both PINN experiments.
Although Section~\ref{sec:model} studies a general reaction--diffusion--advection
system, the numerical inverse problem omits advection because the available
density and count observations do not directly measure directional movement.
We next define the prescribed habitat field and the normalization used to
compute derivatives and train the networks on comparable numerical scales.

On mainland France, $\Omega\subset\mathbb R^2$, the count-scale population field
$u(t,x,y)\ge0$ over 2002--2024 satisfies
\begin{equation}\label{eq:pde}
\frac{\partial u}{\partial t}
 =\nabla\!\cdot\!\big(a(H)\nabla u\big)
   +r(H)u\!\left(1-\frac{u}{K(H)}\right),
\end{equation}
where the prescribed habitat index $H\in[0,1]$ modulates
\begin{equation}\label{eq:coeffs}
\begin{aligned}
a(H)&=D_0(1-\alpha H),\\
r(H)&=r_{\max}[\beta+(1-\beta)H],\\
K(H)&=K_{\max}[\gamma+(1-\gamma)H].
\end{aligned}
\end{equation}
We impose $u(t_0,\cdot)=u_0$ and homogeneous Neumann conditions
$\nabla u\cdot\bn=0$. This is the specialization of
\eqref{q:pde_model}--\eqref{model:data} with zero advection $(b(H)=0)$ and
$\alpha_\partial=1$, subject to the assumptions of
Section~\ref{sec:Qualitative}. Advection is omitted for parsimony: without
independent movement data, density observations may poorly constrain transport,
as the diffusion profile below illustrates. A PINN jointly represents the field
and estimates the free coefficients $D_0,\alpha, r_{\max}, \beta,K_{\max}$ and $\gamma$ \cite{raissi2019physics}.

The prescribed habitat $H(t,x,y)$ is not an additional, independently
observed response variable. It is constructed once from the supplied denoised
field $u_{\mathrm{GLM}}$ and then held fixed during optimization, although it
continues to vary with location and year. Consequently, estimated physical
coefficients are conditional on this reference-derived habitat field. With saturation scale
$u_{\mathrm{sat}}=15$, let
$Z=\operatorname{logit}[\operatorname{clip}(u_{\mathrm{GLM}}/u_{\mathrm{sat}},
\epsilon,1-\epsilon)]$, $\epsilon=10^{-6}$. Mask-normalized Gaussian smoothing gives
\begin{equation}\label{eq:hsmooth}
Z_{\mathrm{es}}=\frac{G_{\sigma_s}*(ZM)}{G_{\sigma_s}*M},
\end{equation}
where$G_{\sigma_s}$ is spatial Gaussian kernel, $M$ is the domain mask to select only the count sites and $\sigma_s=4$ grid cells. With a one-year
temporal bandwidth $\sigma_t$, the index is given by
\begin{equation}\label{eq:htime}
\begin{split}
\widetilde Z(t)&=\frac{\sum_k w_k(t)Z_{\mathrm{es},k}}{\sum_k w_k(t)},\\
w_k(t)&=e^{-(t-t_0-k)^2/(2\sigma_t^2)},\qquad H=\sigma(\widetilde Z).
\end{split}
\end{equation}
Spatial and temporal regularization provide a smooth index that can be evaluated at arbitrary query locations. Habitat gradients use precomputed spatial derivatives and
$\nabla H=H(1-H)\nabla\widetilde Z$; they are numerical coefficient inputs,
not exact automatic derivatives of the interpolated habitat.

For Lambert coordinates, use the isotropic length
$L=\max(x\text{-span},y\text{-span})\approx\SI{972}{\km}$,
$T=t_1-t_0=22$ years, and $U=u_{\mathrm{sat}}=15$:
\begin{equation}
\xt=\frac{x-x_0}{L},\quad\yt=\frac{y-y_0}{L},\quad
\tts=\frac{t-t_0}{T},\quad n=\frac{u}{U}.
\end{equation}
The normalized equation is defined by
\begin{equation}\label{eq:nondim}
\partial_{\tts}n
 =\widetilde\nabla\!\cdot\!\big(\at(H)\widetilde\nabla n\big)
 +\rt(H)n\!\left(1-\frac{n}{\Kt(H)}\right),
\end{equation}
with the coefficient forms in \eqref{eq:coeffs} and physical-unit recovery
\begin{equation}\label{eq:recover}
D_0=\Dt\frac{L^2}{T},\qquad r_{\max}=\frac{\rt_{\max}}{T},\qquad
K_{\max}=\Kt_{\max}U.
\end{equation}
The scale-free parameters are $\alpha,\beta,\gamma$. In the reported fits, $\Kt_{\max}=1.2$ is fixed ($K_{\max}=18$); the other five coefficients are estimated unless diffusion is fixed for profiling.

\subsection{Neural Representation and Physical Objective}
For the first experiment, the PINN approximates the normalized population field by $n_{\mathrm{NN}}(\tts,\xt,\yt;\mathbf w)$, where $\mathbf w$ denotes the trainable network weights. The input consists of normalized time and position, whereas the output is the predicted local population on the normalized scale. The network uses four hidden layers of 128 $\tanh$ units, Xavier initialization, and a softplus output. The smooth activation supports the spatial and temporal derivatives required by the PDE residual, and the softplus output keeps the represented population positive.

A plain multilayer perceptron can preferentially learn smooth, low-frequency
patterns before finer spatial variations (spectral bias). This matters here
because the supplied population field exhibits geographic structure at several
spatial scales. We therefore enrich the spatial inputs using random Fourier
features \cite{rahaman2019spectral,tancik2020fourier},
\begin{equation}\label{eq:fourier}
\begin{split}
\Gamma(\xt,\yt)&=[\sin(2\pi\bB[\xt,\yt]^\top),
                   \cos(2\pi\bB[\xt,\yt]^\top)],\\
\bB_{ij}&\sim\mathcal N(0,\sigma^2),\qquad \bB\in\mathbb R^{m\times2},
\end{split}
\end{equation}
with $m=96$ sampled spatial frequencies and scale $\sigma=5$.
The sine and cosine features encode spatial oscillations of different
frequencies, making it easier for the network to express finer variations
without requiring the original $\tanh$ layers to discover all of them from
raw coordinates alone. The original spatial coordinates and the unembedded
time coordinate are also retained. Fourier features improve the representation
of spatial detail; they do not by themselves enforce the PDE or establish
physical identifiability.
Unconstrained latent variables enforce admissibility through
\begin{equation}\label{eq:links}
\begin{split}
\Dt,\rt_{\max}&=\softplus(\cdot)>0,\qquad \Kt_{\max}=1.2,\\
\alpha,\beta,\gamma&=\sigma(\cdot)\in(0,1).
\end{split}
\end{equation}
Thus $a(H)\ge D_0(1-\alpha)>0$ for each finite parameter setting, although
these links do not impose a uniform positive lower bound over training.

Automatic differentiation of the neural field gives the residual
\begin{equation}\label{eq:residual}
\begin{aligned}
\mathcal R[n]={}&n_{\tts}-\at(H)(n_{\xt\xt}+n_{\yt\yt})\\
 &-\at'(H)(H_{\xt}n_{\xt}+H_{\yt}n_{\yt})\\
 &-\rt(H)n\!\left(1-\frac{n}{\Kt(H)}\right),
\end{aligned}
\end{equation}
where $\at'(H)=-\Dt\alpha$ and $H_{\xt}=L\partial_xH$ (similarly for $y$).
Nested reverse-mode differentiation supplies the first and second state
derivatives. Importantly, $a(H)$ varies in space: expanding
$\nabla\cdot(a(H)\nabla n)$ produces both $a(H)\Delta n$ and
$a'(H)\nabla H\cdot\nabla n$. Retaining the latter contribution avoids
treating habitat-dependent diffusivity as a spatial constant.

Training does not rely on a single target. We combine four complementary
losses: agreement with the supplied field, satisfaction of the PDE at interior
collocation points, agreement with the 2002 initial field, and a no-flux
boundary penalty. The field-reconstruction objective is
\begin{equation}\label{eq:loss}
\mathcal L=\lambda_f\mathcal L_f+\lambda_d\mathcal L_d
             +\lambda_{ic}\mathcal L_{ic}+\lambda_{bc}\mathcal L_{bc},
\end{equation}
where
\begin{align*}
\mathcal L_f&=\frac1{N_f}\sum_i|\mathcal R[n](\bz_i^f)|^2,\\
\mathcal L_d&=\frac1{N_d}\sum_i|n_{\mathrm{NN}}(\bz_i^d)-n_i^\star|^2,\\
\mathcal L_{ic}&=\frac1{N_{ic}}\sum_i|n_{\mathrm{NN}}(0,\boldsymbol\xi_i)-u_{0,i}/U|^2,\\
\mathcal L_{bc}&=\frac1{N_{bc}}\sum_i|\widetilde\nabla n_{\mathrm{NN}}\cdot\bn_i|^2.
\end{align*}
Here $\bz_i^f$ and $\bz_i^d$ denote the normalized space--time coordinates
$(\tts_i,\xt_i,\yt_i)$ of the collocation (residual) and supervised (data)
points, respectively; $\boldsymbol\xi_i=(\xt_i,\yt_i)$ are the spatial
coordinates; and $n_i^\star=u_{\mathrm{GLM}}(t_i,x_i,y_i)/U$ is the supplied
reference value at a supervised point. The data loss $\mathcal L_d$ is a mean
squared error against that fixed denoised field, distinct from fitting the raw
counts of the second experiment. The physics loss $\mathcal L_f$ evaluates the squared PDE residual
at interior collocation points, where no population label is needed.
Latin-hypercube collocation samples cover the space--time domain, with
points outside mainland France rejected. The initial loss
$\mathcal L_{ic}$ uses the 2002 slice of $u_{\mathrm{GLM}}$ to anchor the
start of the trajectory. Finally, $\mathcal L_{bc}$ penalizes the normal
spatial derivative at sampled contour points to approximate the homogeneous
Neumann condition. Boundary normals are estimated from contour tangents;
their orientation does not change the squared penalty.

Each component is averaged over its own sample set, so its magnitude is not
simply proportional to the number of sampled points. The coefficients
$\lambda_f,\lambda_d,\lambda_{ic},\lambda_{bc}$ determine the relative
influence of physical consistency, data agreement, initialization, and
boundary behavior. A small residual does not guarantee a close fit to the
reference, while a small data loss alone does not guarantee a physically
consistent evolution; this motivates balancing both sources of information.
\begin{table}[t]
\caption{Field-reconstruction architecture, sampling, and optimization settings.}
\label{tab:hyper}
\centering
\footnotesize
\setlength{\tabcolsep}{3pt}
\renewcommand{\arraystretch}{1.05}

\begin{tabularx}{\columnwidth}{
    @{}
    >{\raggedright\arraybackslash}p{0.16\columnwidth}
    >{\raggedright\arraybackslash}p{0.32\columnwidth}
    >{\raggedright\arraybackslash}X
    @{}
}
\toprule
Group & Setting & Value \\
\midrule

Network
& hidden layers
& $4\times128$, $\tanh$ \\

& Fourier features $(m,\sigma)$
& $(96,\,5)$ \\

& output map
& softplus \\

\addlinespace[1pt]
Sampling
& collocation $N_f$
& $5000$ \\

& field data $N_d$
& $60\,000$ ($42\,000$ train / $18\,000$ val) \\

& initial cond.\ $N_{ic}$
& $2500$ \\

& boundary $N_{bc}$
& $1200$ \\

\addlinespace[1pt]
Loss
& $(\lambda_f,\lambda_d,\lambda_{ic},\lambda_{bc})$
& $(0.15,\,6,\,3,\,0.05)$ \\

& residual ramp $S_{\mathrm{ramp}}$
& $900$ \\

\addlinespace[1pt]
Optim.
& Adam (cosine)
& $5000$, $\mathrm{lr}=3\!\times\!10^{-3}$ \\

& L-BFGS (strong Wolfe)
& $500$ \\

\addlinespace[1pt]
Scales
& $L,\,T,\,U$
& \SI{972}{\km}, $22$, $15$ \\

\bottomrule
\end{tabularx}
\end{table}

\subsection{Optimization and Conditional Coefficient Estimation}
\label{sec:identif}\label{sec:profilemeth}
The network weights and the free physical coefficients are optimized jointly.
We first use Adam with cosine learning-rate decay and increase the weight on
the PDE residual gradually from zero to its nominal value over 900 iterations.
This warm-up allows the data and initial-condition terms to establish a
reasonable field representation before the full differential constraint is
applied. It also reduces the risk of a degenerate fit in which diffusion and
growth collapse to small values merely to make the residual easy to minimize.
A subsequent L-BFGS stage with strong-Wolfe line search refines the solution
(Table~\ref{tab:hyper}). This schedule is an optimization choice, not a proof
that the recovered coefficients are unique or physically identifiable.

This inverse problem is conditional on the supplied denoised reference
$u_{\mathrm{GLM}}$ and habitat index $H$. The raw counts are not direct
training targets; yet they are not independent of the model either, because the
same counts were used to fit the GLM that produced $u_{\mathrm{GLM}}$ and $H$.
The raw-count agreement in Table~\ref{tab:val} is therefore a consistency
check, not an independent validation: genuine independent validation would
require counts withheld from the construction of $u_{\mathrm{GLM}}$ and $H$. To assess diffusion sensitivity, $D_0$ is fixed successively
and the field and remaining free coefficients are reoptimized. The resulting
prediction-misfit profile diagnoses discrimination among sampled values; without
a likelihood-based cutoff, it gives neither a confidence interval nor a
calibrated upper bound.

\subsection{Adaptive Observation Model for Raw Counts}\label{sec:hybrid_count}
The first experiment reconstructs a gridded reference; the second asks a
different question: can a PDE-constrained latent state help predict individual field count? Counts are nonnegative integers, frequently equal to zero, and
more variable than a smooth density field. We therefore introduce an
observation model from the yellowhammer benchmark \cite{Alassani} linking the latent state to the recorded count at each site
and year. It combines a count-level GLM, the PINN state, and an adaptive
nonlinear correction. The extension is supervised with count $y_i=\texttt{EMBCIT}$
and covariates $\mathbf c_i$ from
\texttt{Yellowhammer\_Clim\_}\allowbreak\texttt{Bioclim\_CLC\_}\allowbreak\texttt{2002\_2024.csv}.
Its 14 tabular predictors are the two coordinates (columns \texttt{Latitude}
and \texttt{Longitude}), BIO1, BIO2, CLC231, CLC211, CLC242, CLC311, CLC112,
CLC243, CLC312, CLC313, CLC324, and Year. The supplied habitat and 2002
initial-state maps remain fixed. Habitat queries are evaluated from the available annual reference slices
throughout 2002--2024.

With standardized predictors $\bar{\mathbf c}_i$, define
\begin{equation}\label{eq:hybrid_coords}
\mathbf q_i=\left(\frac{t_i-2002}{22},
                   \frac{x_i-x_{\min}}L,\frac{y_i-y_{\min}}L\right).
\end{equation}

The positive state $n_\psi(\mathbf q_i)$ gives the count-scale proxy $Un_\psi(\mathbf q_i)$. This is a continuous latent estimate, not the
observed count itself. A separate penalized Poisson GLM supplies $\mu_i^{\mathrm{GLM}}$, using the
14 linear predictors and squares of BIO1, BIO2, and the nine CLC variables \cite{Alassani}.
This observation-level GLM and all scalers are fitted only on current training
rows; it is distinct from the supplied gridded reference $u_{\mathrm{GLM}}$ .
The GLM provides an observation-level statistical estimate, whereas the
PINN state incorporates the assumed space--time dynamics. Rather than assigning
a fixed coefficient to either contribution at all sites, we train a small
network called a gate to choose a location- and observation-dependent mixing
weight. A feature encoder $h_\phi$ feeds scalar-output heads $g_\phi$
(for the gate) and $d_\phi$ (for an additional bounded correction):
\begin{align}
w_i&=0.15+0.60\,\sigma\!\left(g_\phi(h_\phi(\bar{\mathbf c}_i),\mathbf q_i,H_i)\right),\\
\delta_i&=0.65\tanh\!\left(d_\phi(h_\phi(\bar{\mathbf c}_i))\right).
\label{eq:hybrid_gate}
\end{align}
The predicted count is
\begin{align}
\ell_i&=(1-w_i)\log\mu_i^{\mathrm{GLM}}\nonumber\\
       &\quad+w_i\log(Un_\psi(\mathbf q_i))+\delta_i,\\
\widehat\mu_i&=\exp[\operatorname{clip}(\ell_i,-7,\log40)].
\label{eq:hybrid_mean}
\end{align}
Positive floors precede the logarithms. Before clipping, the equation is
equivalent to
$\widehat\mu_i=(\mu_i^{\mathrm{GLM}})^{1-w_i}
(Un_\psi(\mathbf q_i))^{w_i}e^{\delta_i}$: it is a geometric, rather
than an arithmetic, mixture. The gate satisfies $0.15<w_i<0.75$, so both
sources retain some weight, while $\delta_i$ allows a bounded learned
adjustment beyond that mixture. The clipping limits are numerical safeguards,
not ecological parameters. Neither the gate nor its magnitude is a detection
probability or a direct measurement of the physical contribution. The count
loss backpropagates through the observation model to the same latent field
that is regularized by the PDE.

For normalized time $\tau$ and space $\boldsymbol\xi$, that constraint is
\begin{equation}\label{eq:hybrid_residual}
\begin{split}
\mathcal R_\psi={}&\partial_\tau n_\psi
 -\nabla_{\boldsymbol\xi}\!\cdot[\widetilde a(H)\nabla_{\boldsymbol\xi}n_\psi]\\
 &-\widetilde r(H)n_\psi\left(1-\frac{n_\psi}{\widetilde K(H)}\right),
\end{split}
\end{equation}
where
\begin{align}
\widetilde a(H)&=\widetilde D_0(1-\alpha H),\\
\widetilde r(H)&=\widetilde r_{\max}[\beta+(1-\beta)H],\\
\widetilde K(H)&=1.2[\gamma+(1-\gamma)H].
\end{align}
As in \eqref{eq:residual}, the divergence includes habitat gradients in
normalized units. The links in \eqref{eq:links} constrain the jointly optimized
coefficients. Using $n_\psi$ in the PDE and $15n_\psi$ for counts is consistent
with \eqref{eq:recover}; the fixed capacity limit is $K_{\max}= 18$ on the count scale.

We now specify how this second experiment is trained. The primary count loss $\mathcal L_{\mathrm{data}}$
penalizes the squared discrepancy between the observed count and the predicted
mean $\widehat\mu_i$, normalized by the variance of the current training
counts. The anchor loss $\mathcal L_{\mathrm{anchor}}$ discourages the latent count-scale state from drifting
too far from the count-level GLM, while the initial-condition loss $\mathcal L_{\mathrm{IC}}$ relates it
to the prescribed 2002 gridded reference. For a minibatch $\mathcal B$ and
$s_{\mathrm{tr}}^2=\operatorname{Var}_{\mathrm{tr}}(y)+10^{-6}$, define
\begin{align}
\mathcal L_{\mathrm{data}}&=\frac{\sum_{i\in\mathcal B}(y_i-\widehat\mu_i)^2}
                                  {|\mathcal B|s_{\mathrm{tr}}^2},\\
\mathcal L_{\mathrm{anchor}}&=\frac{\sum_{i\in\mathcal B}(Un_\psi(\mathbf q_i)-\mu_i^{\mathrm{GLM}})^2}
                                    {|\mathcal B|s_{\mathrm{tr}}^2},\\
\mathcal L_{\mathrm{IC}}&=\frac1{N_0}\sum_j
      [n_\psi(0,\boldsymbol\xi_j)-n_{0,j}^{\mathrm{ref}}]^2,
\label{eq:hybrid_ic}
\end{align}
where $n_{0,j}^{\mathrm{ref}}=u_{\mathrm{GLM}}(2002,\mathbf x_j)/U$.

The PDE loss $\mathcal L_{\mathrm{PDE}}$ averages $\mathcal R_\psi^2$ at interior points; the boundary
loss averages $(\nabla_{\boldsymbol\xi}n_\psi\cdot\boldsymbol\nu)^2$ at
points shifted 1.5 km inward from the contour, an approximate Neumann penalty. 

The count data contain many zeros and can exhibit variability beyond that
allowed by a Poisson distribution, whose conditional variance equals its
mean. We therefore add an auxiliary zero-inflated negative-binomial (ZINB) 
negative log-likelihood \cite{minami2007modeling}. A negative-binomial component accommodates
extra-Poisson dispersion, and a separate mixture component allows additional
zero counts. In the ZINB model, a zero can arise either from the extra-zero
component or from the negative-binomial distribution. This is a flexible
statistical description of zeros, not a claim that each zero corresponds to a
verified ecological absence.

Specifically, the extra-zero mixing probability is
$\pi_i=0.8\sigma(p_\phi(h_\phi(\bar{\mathbf c}_i)))$, the
negative-binomial dispersion is learned and positive, and its component mean is
$m_i=\operatorname{clip}(\widehat\mu_i/(1-\pi_i),10^{-5},100)$.
Without clipping, the mean of the ZINB mixture is
$(1-\pi_i)m_i=\widehat\mu_i$; thus the auxiliary distribution is linked
to the same point prediction used by the squared-error loss. The ZINB term
adds information about the plausibility of observed count values and zeros,
but does not replace the main prediction $\widehat\mu_i$, which is also the
quantity used to compute FIT. Its inclusion is a modeling choice; the present
experiments do not separately establish the improvement attributable to ZINB.

The complete objective is
\begin{equation}\label{eq:hybrid_loss}
\begin{split}
\mathcal {L}=&\mathcal{L}_{\mathrm{data}}+0.05\mathcal{L}_{\mathrm{ZINB}}
 +0.03\mathcal{L}_{\mathrm{anchor}}+3\mathcal{L}_{\mathrm{IC}}\\
 &+s(k)(\lambda_{\mathrm{PDE}}\mathcal{L}_{\mathrm{PDE}}
                         +0.005\mathcal{L}_{\mathrm{BC}}).
\end{split}
\end{equation}
The schedule $s(k)$ is zero in pretraining, ramps linearly, then equals one
in joint refinement. The IC loss stays active throughout. The gate is lower
bounded at $0.15$ (range $[0.15,0.75]$), which keeps the physical state from
being switched off entirely, and the gate-prior penalty weight is zero.
\subsection{Count-Model Training and RF Control}\label{sec:hybrid_training}
The count-state network has four 128-unit $\tanh$ layers, 64 spatial Fourier
frequencies at scale 5, and a softplus output. The observation encoder uses
96 and 64 SiLU units with dropout 0.15 and 0.10; the gate has 48 hidden units
and dropout 0.05. These settings differ from the field configuration.

The observation-level network is trained in three consecutive phases. The
initial phase emphasizes agreement with counts and the prescribed initial
state ($\mathcal L_{\mathrm{data}}$, $\mathcal L_{\mathrm{ZINB}}$,
$\mathcal L_{\mathrm{anchor}}$, and $\mathcal L_{\mathrm{IC}}$; here $s(k)=0$,
so the PDE residual is inactive). The second phase progressively activates the
PDE residual (the $s(k)\lambda_{\mathrm{PDE}}\mathcal L_{\mathrm{PDE}}$ and
$s(k)\,0.005\,\mathcal L_{\mathrm{BC}}$ terms ramp in). The last phase refines
the coupled physical and observation models with the full loss (all terms of
Eq.~\eqref{eq:hybrid_loss}, with $s(k)=1$). This ordering is intended to avoid
forcing the latent field to satisfy the equation before learning a reasonable
data-supported representation.
The pilot uses 200 pretraining, 300 ramp, and 700 refinement updates. Each
reported ``epoch'' is one minibatch step. AdamW restarts at each phase with
learning rates $2\times10^{-3}$, $1.2\times10^{-3}$, and $8\times10^{-4}$,
cosine decay to 3\%, weight decay $2\times10^{-5}$, and gradient-norm clipping
at 5. Data, PDE, IC, and boundary batches contain 2048, 768, 512, and 256 points,
respectively. Fixed PDE, IC, and boundary pools contain 20,000, 2500, and
3000 points. Full-training
evaluation occurs every 50 updates with dropout disabled; L-BFGS is disabled.

The PDE weight is fixed at $\lambda_{\mathrm{PDE}}=0.05$. Selecting it by
validation FIT systematically drove it toward its smallest candidate, because a stronger residual penalty trades count fit for physical consistency; we
therefore fix a small positive weight, together with the gate lower bound above,
so that the dynamical constraint stays active throughout training. All reported
runs use a fixed $1200$-update refit per draw.

The RF control is refitted on each outer training subset using 500 bootstrap
trees, four candidate predictors per split, minimum leaf size five, and
squared-error regression. It shares the 14 tabular predictors, including Year,
but not the hybrid's supplied habitat and initial-state maps. The benchmark
report's R-based RF used 13 predictors without Year; its 100-draw mean FIT
of $19.3\%$ is contextual, not the paired baseline here.

\section{Results and Discussion}\label{sec:results}
\subsection{Data and Evaluation Scope}\label{sec:setup}
The data comprise $22\,641$  FBBS counts from 2002--2024
(range 0--27, mean 1.81, 55\% zeros) and a denoised field on a
\SI{2}{\km} grid ($487\times479$, 23 annual slices, 2002--2024).
Field agreement uses $R^2$, correlation, and RMSE; the separate supervised
count pilot uses FIT. The field reconstruction is evaluated on a disjoint
train/validation partition with seed selection, described below. Auxiliary
raw-count checks remain conditional on the shared reference and habitat
provenance.

\subsection{Field Reconstruction and Ablation}
\label{sec:ablation}\label{sec:recon}
Table~\ref{tab:ablation} summarizes the design sequence. (A) Direct count fitting with a Multi-Layer Perceptron (MLP) yields $R^2=0.21$, with diffusion approaching zero, growth falling to
$\SI{4e-3}{yr^{-1}}$, and  carring capacity falling to 0.86 birds. (B) Underfits of the denoised field: training/evaluation $R^2=0.49$ and
predictions peak at 5.7 versus reference peaks of 15. Fourier features permit
training $R^2=0.83$ without physics. (C) With physics, $\lambda_f=1$ yields
$R^2=0.52$, whereas $\lambda_f=0.15$ yields the adopted configuration (D).
These results concern representation and fitting, not proof of coefficient
identifiability or independent generalization.
\begin{table}[t]
\caption{Field-experiment ablation: targets, architecture, and PDE weight.}
\label{tab:ablation}
\centering
\footnotesize
\setlength{\tabcolsep}{3pt}
\renewcommand{\arraystretch}{1.08}
\begin{tabularx}{\columnwidth}{
    @{}
    c
    >{\raggedright\arraybackslash}X
    c
    c
    >{\raggedright\arraybackslash}p{0.27\columnwidth}
    @{}
}
\toprule
\# & Configuration & $\lambda_f$ & $R^2$ & Parameters \\
\midrule
A  & Counts, plain MLP        & 1 & $0.21^{\dagger}$ & Collapsed ($D_0,r\!\to\!0$) \\
B  & Field, plain MLP         & 1 & 0.49            & Stable, underfit \\
-- & Field, Fourier, no physics & 0 & $0.83^{\ddagger}$ & Not estimated \\
C  & Field, Fourier           & 1 & 0.52            & Estimated, over-smoothed \\
\textbf{D} & \textbf{Field, Fourier} & \textbf{0.15} & \textbf{0.66} & \textbf{Estimated} \\
\bottomrule
\end{tabularx}
\vspace{2pt}
\raggedright
\scriptsize
$^{\dagger}$ Evaluated on counts (different target).
$^{\ddagger}$ Training fit; no held-out generalization constraint.
\end{table}

\subsection{Partitioned Reconstruction with Seed Selection}
\label{sec:field_partition}
By considering the denoised field, the adopted configuration~(D) is evaluated under a disjoint partition. One sampled
set of $60\,000$ field records is split into $42\,000$ training and $18\,000$
validation records, with separate collocation, initial-condition, and boundary
samples. Records are disjoint; distinct locations additionally require
duplicate-location checks. Five random seeds are trained and the seed with the
largest field-validation $R^2$ is retained. Because this holdout selects the
seed, it is a selection-validation result, not an untouched test; random
neighboring locations may cross the split, so the experiment does not assess
wholly unseen regions.

\begin{figure*}[!tp]
\centering\includegraphics[width=\textwidth]{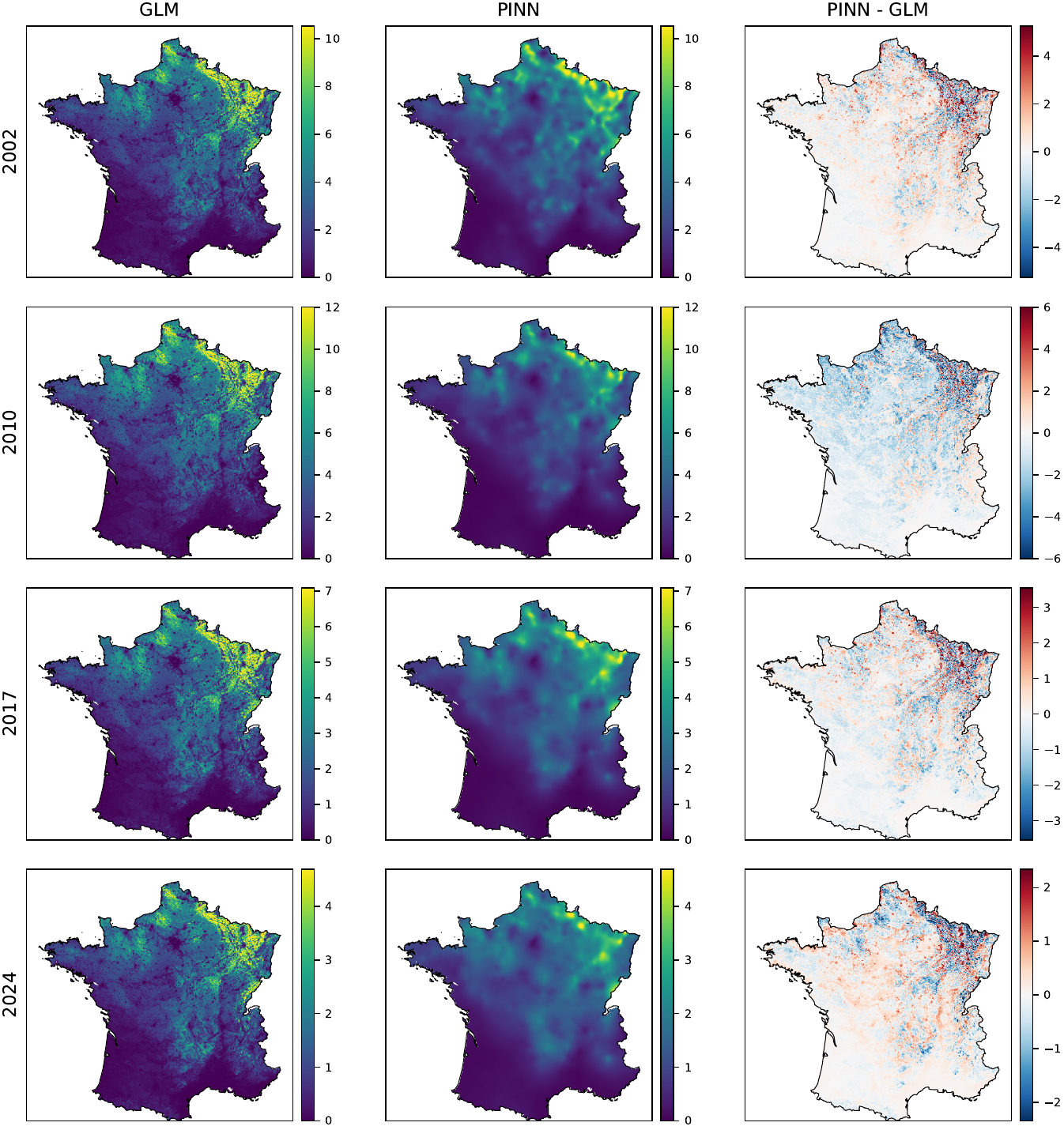}
\caption{Reference (left), reconstruction (center), and pointwise difference
(right) at four epochs.}
\label{fig:yearpanels}
\end{figure*}

\begin{figure}
\centering\includegraphics[width=\columnwidth]{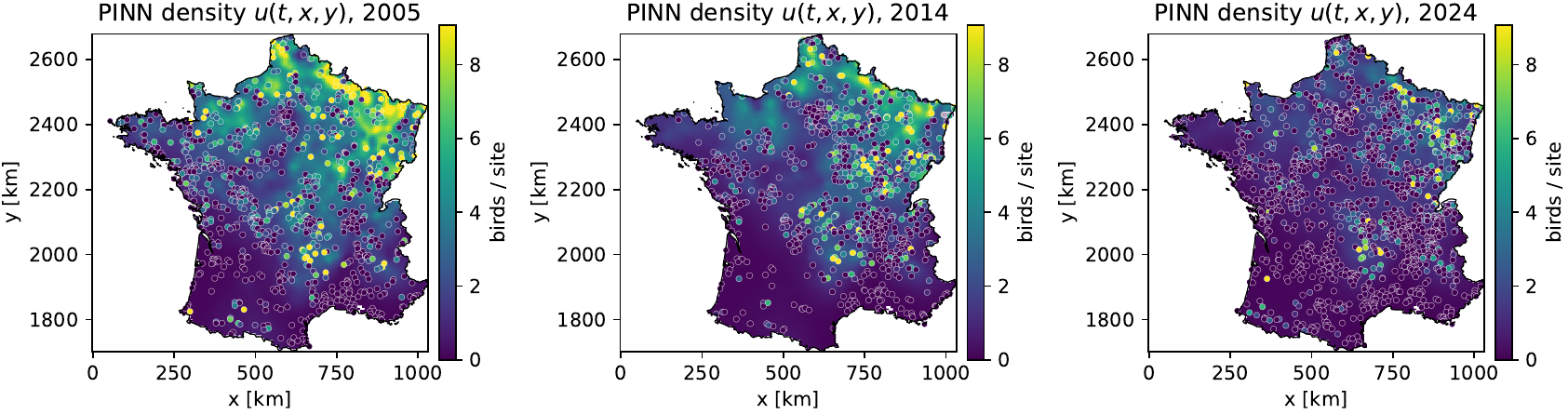}
\caption{Predicted density and raw observations at three epochs across 2002--2024.}
\label{fig:maps}
\end{figure}

\begin{figure}
\centering\includegraphics[width=\columnwidth]{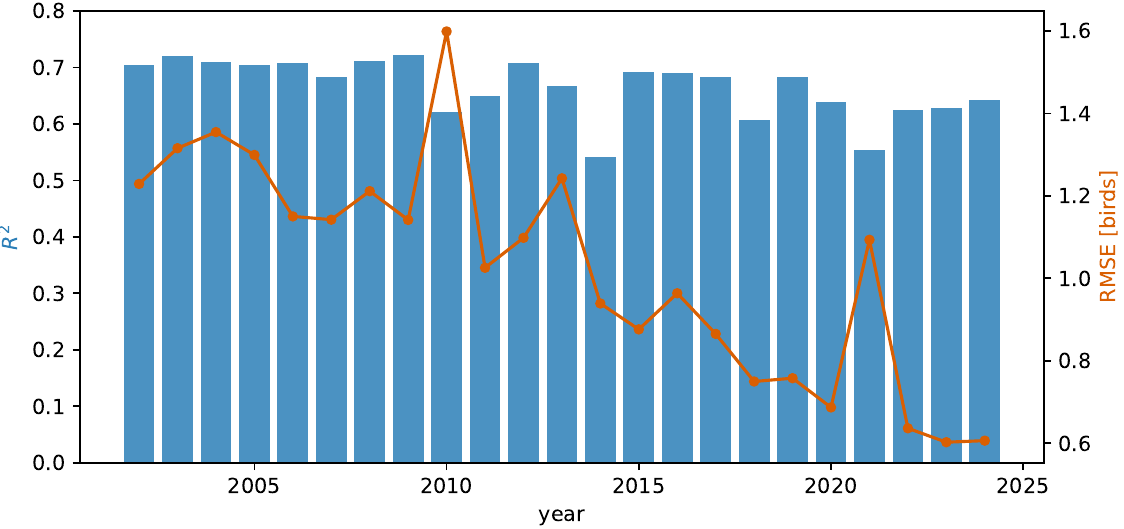}
\caption{Annual full-grid $R^2$ and RMSE over 2002--2024; the RMSE peak occurs in 2010.}
\label{fig:peryearfig}
\end{figure}

\begin{figure}
\centering\includegraphics[width=\columnwidth]{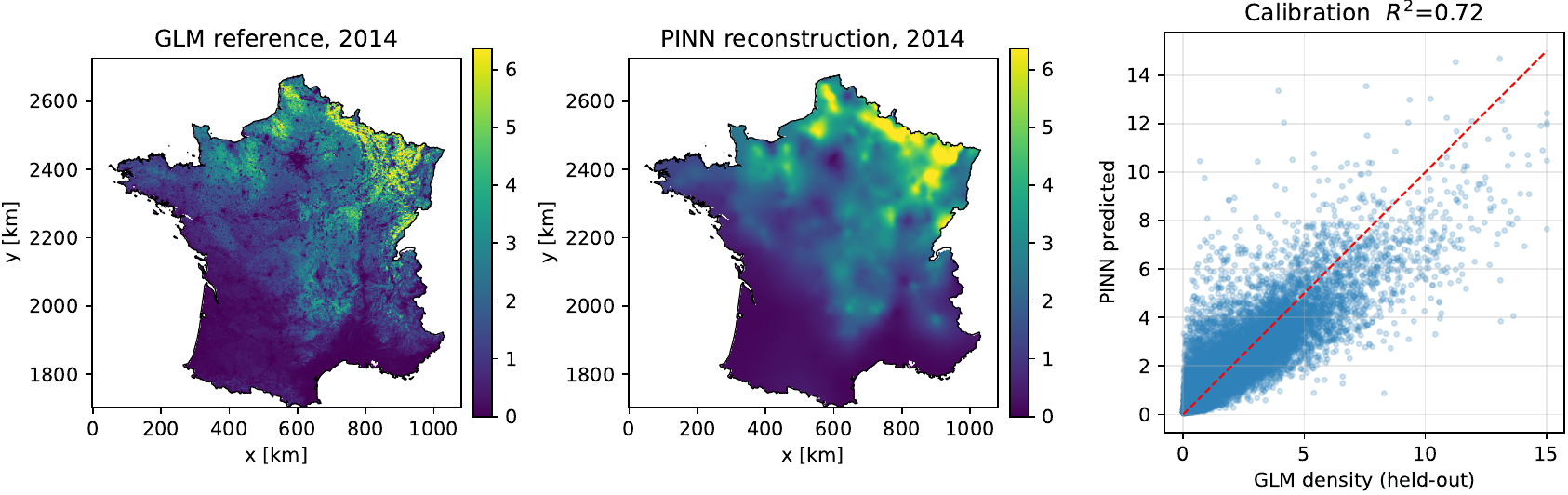}
\caption{Reference and reconstructed 2014 fields, with the evaluation scatter
($R^2=0.72$).}
\label{fig:recon}
\end{figure}

The selected run reaches field-validation $R^2=0.716$, correlation $0.846$,
RMSE $1.05$ birds, MAE $0.65$ and FIT $46.7$   (Table~\ref{tab:val}). Its maps recover a
northern/northeastern high-density region and lower densities in the south and
west, while smoothing fine-scale reference structure (Figs.~\ref{fig:yearpanels}, \ref{fig:maps} and \ref{fig:recon}). Full-grid
annual $R^2$ ranges from 0.54 to 0.72 (mean 0.66), with correlation up to 0.85;
RMSE peaks in 2010 (Table~\ref{tab:peryear},
Fig.~\ref{fig:peryearfig}). These full-grid scores include training locations.

Against raw counts, the field-trained model gives RMSE 2.63, MAE 1.74,
$R^2=0.248$, correlation 0.498 and FIT $13.3$  (Table~\ref{tab:val}). Counts are not direct
targets of that PINN loss, and their independence from the supplied maps is
unestablished. No irreducible observation-noise ceiling is estimated.
\begin{table}[t]
\caption{Field selection-validation and auxiliary raw-count agreement. In the
field-reconstruction experiment the target is the denoised reference
$z_i=u_{\mathrm{GLM}}$ and the prediction is the PINN field $\widehat z_i=\widehat u$,
evaluated on held-out locations; an auxiliary check reuses the raw count
$z_i=y_i$ with the scaled latent field $\widehat z_i=U\widehat n_\theta$ as prediction.}
\label{tab:val}
\centering
\footnotesize
\setlength{\tabcolsep}{3pt}
\resizebox{\columnwidth}{!}{%
\begin{tabular}{lccccc}
\toprule
Target & RMSE & MAE & $R^2$ & corr & FIT (\%)\\
\midrule
Denoised field (validation) & 1.05 & 0.65 & 0.716 & 0.846 & 46.7\\
Raw counts (auxiliary)      & 2.63 & 1.74 & 0.248 & 0.498 & 13.3\\
\bottomrule
\end{tabular}%
}
\end{table}

\begin{figure*}[t]
\centering\includegraphics[width=\textwidth]{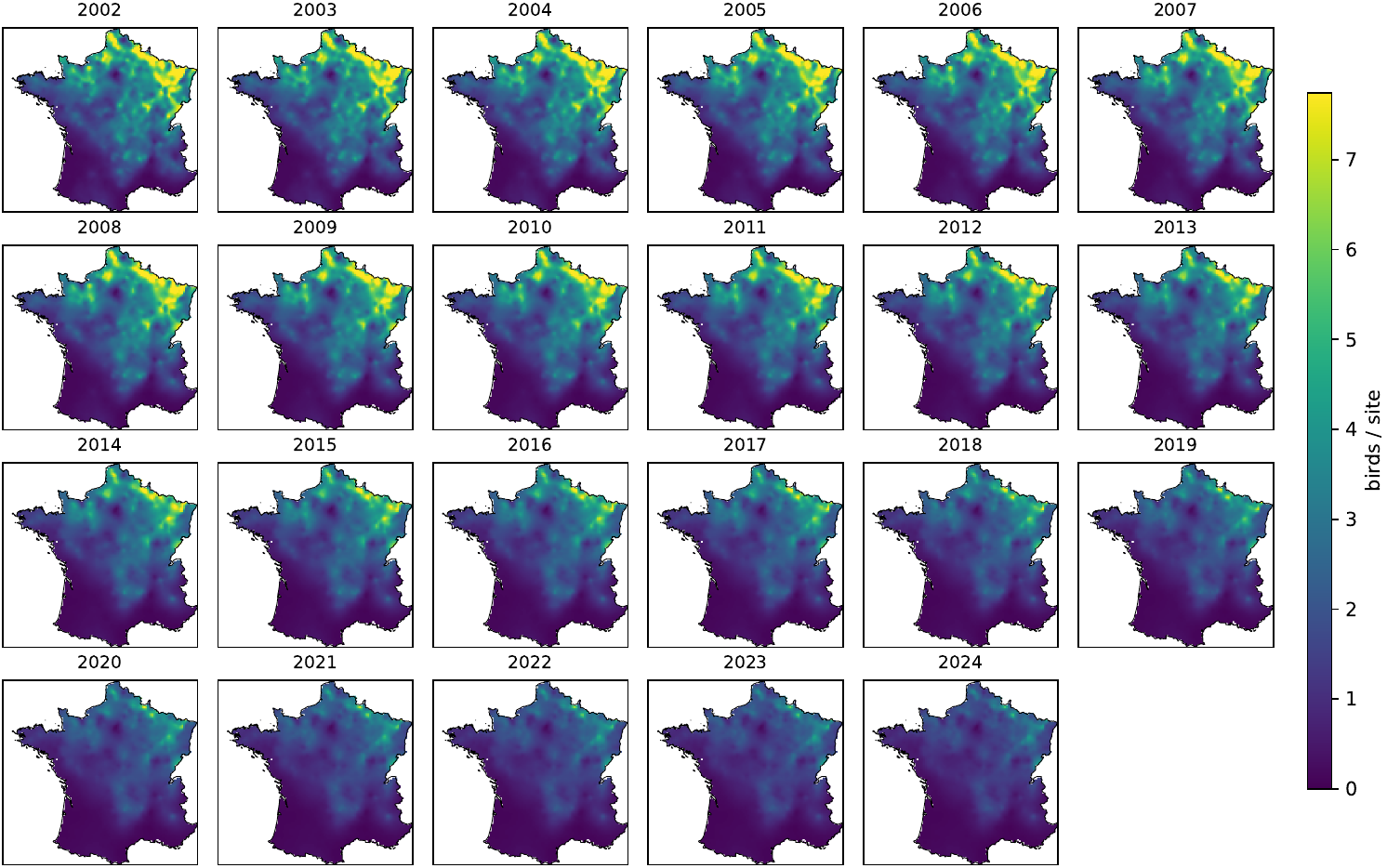}
\caption{Annual density reconstruction on a common scale over 2002--2024, with
all years reconstructed from the extended reference field.}
\label{fig:allyears}
\end{figure*}

\begin{figure*}[!tp]
\centering\includegraphics[width=\textwidth]{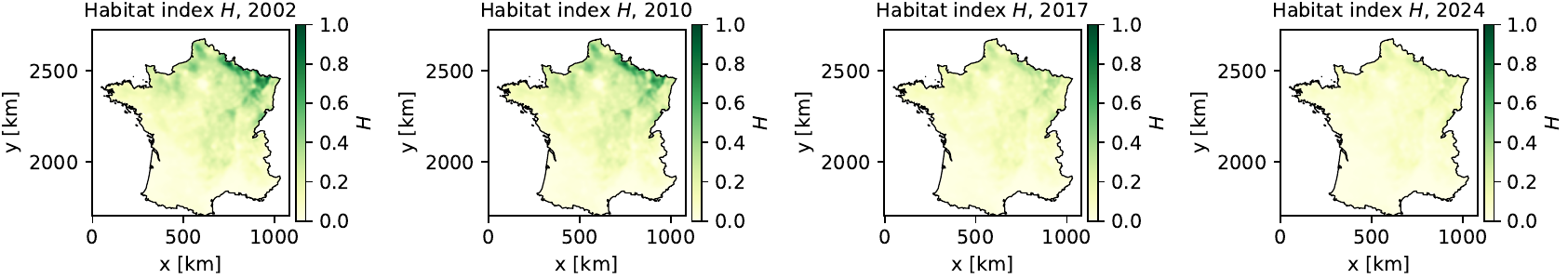}
\caption{Supplied habitat index at four epochs, with declining high-index areas
in the northeast.}
\label{fig:habitatmaps}
\end{figure*}

\begin{figure}
\centering\includegraphics[width=\columnwidth]{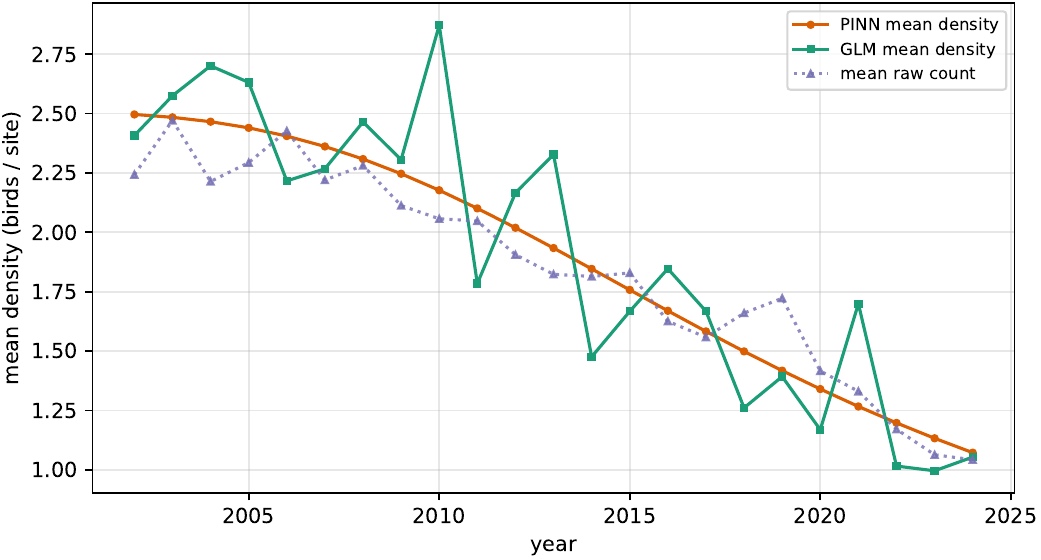}
\caption{National mean density: reconstructed field (solid), reference
(squares), and aggregate counts (dotted) over 2002--2024.}
\label{fig:traj}
\end{figure}

The annual reconstruction and habitat maps show declining mean density and a
northeastward concentration of high densities
(Figs.~\ref{fig:allyears} and \ref{fig:habitatmaps}). The national trajectory
tracks the reference across the full 2002--2024 window (Fig.~\ref{fig:traj}).
\begin{table}[t]
\caption{Annual full-grid agreement with the denoised reference (includes training locations).}
\label{tab:peryear}
\centering\footnotesize
\begin{tabular}{cccc|cccc}
\toprule
Year & $R^2$ & RMSE & corr & Year & $R^2$ & RMSE & corr\\
\midrule
2002 & 0.70 & 1.23 & 0.84 & 2014 & 0.54 & 0.94 & 0.84\\
2003 & 0.72 & 1.32 & 0.85 & 2015 & 0.69 & 0.88 & 0.84\\
2004 & 0.71 & 1.35 & 0.85 & 2016 & 0.69 & 0.96 & 0.84\\
2005 & 0.70 & 1.30 & 0.84 & 2017 & 0.68 & 0.87 & 0.83\\
2006 & 0.71 & 1.15 & 0.85 & 2018 & 0.61 & 0.75 & 0.83\\
2007 & 0.68 & 1.14 & 0.84 & 2019 & 0.68 & 0.76 & 0.83\\
2008 & 0.71 & 1.21 & 0.85 & 2020 & 0.64 & 0.69 & 0.82\\
2009 & 0.72 & 1.14 & 0.85 & 2021 & 0.55 & 1.09 & 0.82\\
2010 & 0.62 & 1.60 & 0.84 & 2022 & 0.62 & 0.64 & 0.81\\
2011 & 0.65 & 1.03 & 0.85 & 2023 & 0.63 & 0.60 & 0.81\\
2012 & 0.71 & 1.10 & 0.84 & 2024 & 0.64 & 0.61 & 0.80\\
2013 & 0.67 & 1.24 & 0.84 & \textbf{mean} & \textbf{0.66} & \textbf{1.03} & \textbf{0.83}\\
\bottomrule
\end{tabular}
\end{table}


\subsection{Coefficient Estimates, Diffusion Sensitivity, and PDE Consistency}
\label{sec:params}\label{sec:profile}
\begin{figure}
\centering\includegraphics[width=\columnwidth]{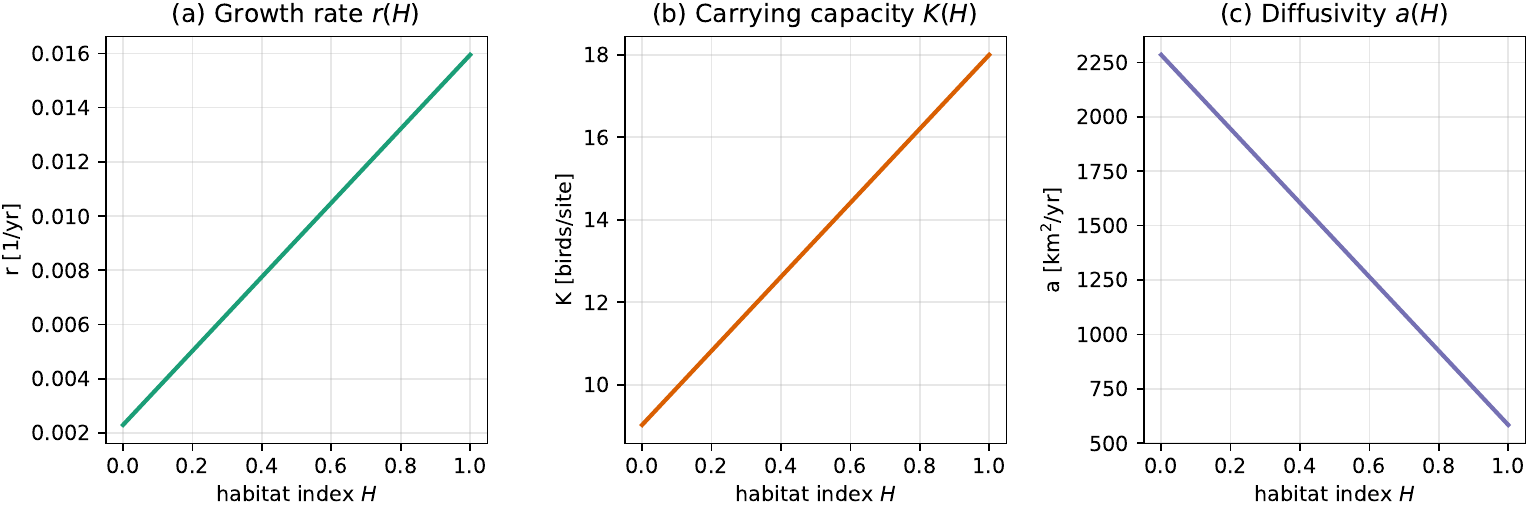}
\caption{Conditional habitat responses: growth, carrying capacity, and weakly
constrained diffusion.}
\label{fig:response}
\end{figure}

\begin{figure}
\centering\includegraphics[width=\columnwidth]{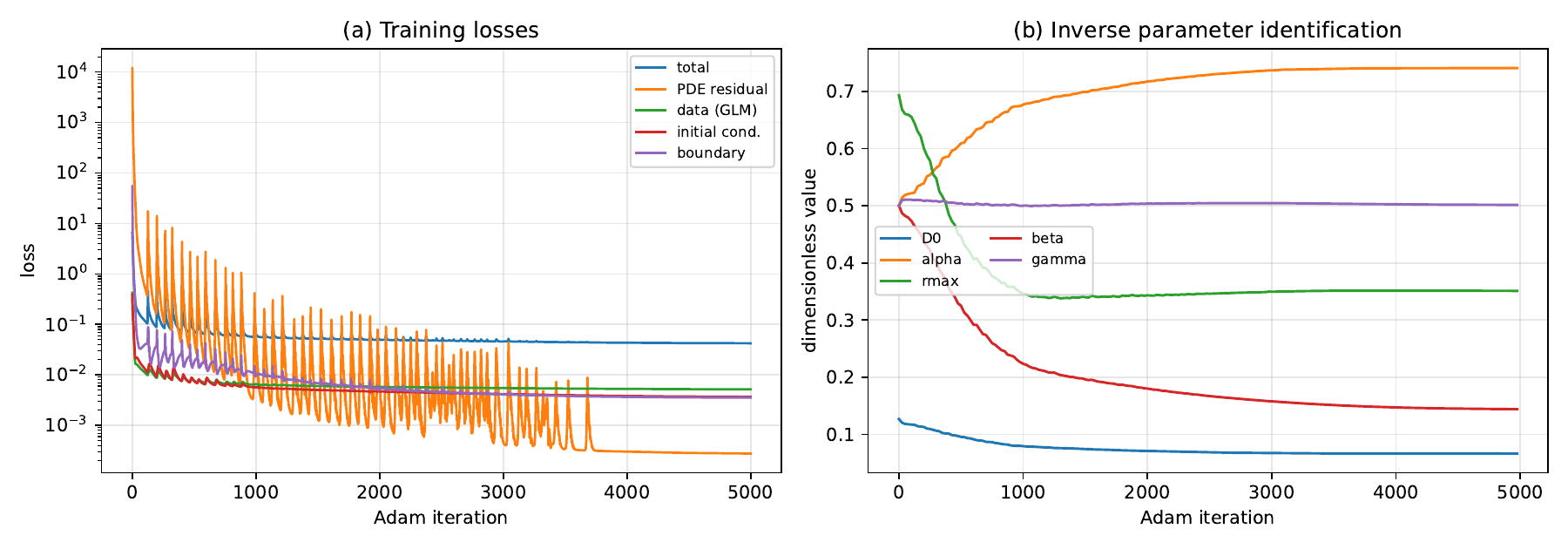}
\caption{Training loss components (left) and dimensionless coefficient
trajectories (right).}
\label{fig:conv}
\end{figure}

Table~\ref{tab:params} reports estimates converted using \eqref{eq:recover}.
For $r_{\max}=\SI{0.0159}{yr^{-1}}$, $\beta=0.144$, and $\gamma=0.501$, the
habitat-response curves increase from approximately $2.3\times10^{-3}$ to
$\SI{1.6e-2}{yr^{-1}}$ for growth (sevenfold), and from 9.0 to 18 birds/site
for capacity (twofold), as $H$ increases from zero to one
(Fig.~\ref{fig:response}). These are conditional model responses; smooth
training trajectories (Fig.~\ref{fig:conv}) alone do not establish stable
ecological identification. Variation between fits should not be interpreted as
evidence of invariant parameter estimates.
\begin{table}[t]
\caption{Conditional coefficient estimates; capacity is fixed.}
\label{tab:params}
\centering\footnotesize
\begin{tabular}{@{}llll@{}}
\toprule
Parameter & Dimensionless & Physical & Status\\
\midrule
$r_{\max}$ & $\rt_{\max}=0.351$ & \SI{0.0159}{yr^{-1}} & estimated\\
$\beta$ & $0.144$ & $0.144$ & estimated\\
$\gamma$ & $0.501$ & $0.501$ & estimated\\
$K_{\max}$ & $\Kt_{\max}=1.2$ & $18$ birds & anchored\\
$D_0$ & ---$^{\dagger}$ & reaction-dom. & weakly constrained \\
$\alpha$ & $0.744$ & $0.744$ & couples to $D_0$\\
\bottomrule
\end{tabular}\\[2pt]
\raggedright\scriptsize $^{\dagger}$No point estimate is reported; only an upper bound is identifiable (see the diffusion-misfit profile, \S\ref{sec:profile}).
\end{table}

The diffusion profile favors the listed $D_0=0$ case and shows limited
sensitivity to moderate diffusion (Table~\ref{tab:profile}). It supports a reaction-dominated fit within the
explored model class, rather than a unique dispersal estimate or calibrated
confidence bound. It does not profile the hybrid observation model.
\begin{table}[htbp]
\caption{Prediction-misfit profile of the diffusion coefficient}
\label{tab:profile}
\centering\footnotesize
\begin{tabular}{rcc}
\toprule
$D_0$ [\si{\km^2\per yr}] & held-out misfit ($\times10^{-3}$) & held-out $R^2$\\
\midrule
0    & 6.71 & 0.664\\
215  & 7.16 & 0.648\\
429  & 7.36 & 0.643\\
859  & 7.51 & 0.641\\
1718 & 7.96 & 0.627\\
\bottomrule
\end{tabular}
\end{table}

At the field operating point, residual RMS, mean absolute value, and maximum
absolute value are $5.7\times10^{-2}$, $4.4\times10^{-2}$, and 0.27 on the
evaluated collocation set. These dimensionless diagnostics certify neither
global solution accuracy nor coefficient identifiability and do not describe
the separate count experiment.

\subsection{Paired Raw-Count Prediction Comparison}\label{sec:count_benchmark}
The pilot uses the first ten of the benchmark's 100 supplied 70/30
estimation/validation partitions.
Headerless, one-based row indices are converted to zero-based positions.
Each model is trained and evaluated on the same respective rows. These pooled
2002--2024 splits assess withheld-record prediction, not future years or
spatially isolated regions.

Prediction quality is evaluated using the FIT score defined earlier in
\eqref{eq:benchmark_fit}, computed separately on each validation subset.
Because FIT is nonlinear in $R^2$, the average FIT cannot be reconstructed
from an average $R^2$. Moreover, field-reconstruction and count-prediction
scores concern different target variables and must not be compared directly.
\begin{table}[t]
\centering\footnotesize
\caption{Hybrid versus Random Forest on the benchmark 70/30 draws. The ten-draw
pilot documents the procedure; the one-hundred-draw run is the reference result.
SD is between-draw sample variability, not a confidence interval. Both models
share 14 tabular predictors; only the hybrid receives the supplied maps. In the
count-prediction experiment (Sec.~\ref{sec:count_benchmark}) the target is the
raw single-visit count $z_i=y_i$, and the prediction is the hybrid count mean
$\widehat z_i=\widehat\mu_i$ of Eq.~\eqref{eq:hybrid_mean}.}
\label{tab:hybrid_rf_pilot}
\setlength{\tabcolsep}{4pt}
\begin{tabular}{@{}llrr@{}}
\toprule
Protocol & Model & \shortstack[r]{Mean FIT\\(\%)} & \shortstack[r]{SD\\(pts)}\\
\midrule
\multirow{2}{*}{Pilot (10 draws)}
 & Random Forest              & 20.85 & 0.89\\
 & Adaptive-gated hybrid PINN & 21.04 & 1.37\\
\midrule
\multirow{2}{*}{Full (100 draws)}
 & Random Forest              & 20.77 & 1.25\\
 & Adaptive-gated hybrid PINN & 20.25 & 1.68\\
\bottomrule
\end{tabular}
\par\smallskip
\begin{tabular}{@{}p{0.72\columnwidth}r@{}}
\toprule
Paired summary (100 draws): hybrid minus RF & Value\\
\midrule
Mean FIT difference (percentage points) & $-0.53$\\
Draws favoring the hybrid & $36/100$\\
\bottomrule
\end{tabular}
\end{table}
Table~\ref{tab:hybrid_rf_pilot} summarizes the predictive
performance of the proposed adaptive-gated hybrid PINN
and the Random Forest baseline under the official 70/30
benchmark partitions.

We first evaluated both models on a ten-draw pilot before
extending the comparison to all 100 draws. In the pilot
experiment, the hybrid PINN achieved a slightly higher
mean FIT $(21.04\%)$ than Random Forest $(20.85\%)$.
However, this small advantage was not maintained over
the complete benchmark.

Across 100 draws, Random Forest achieved a mean FIT of
$20.77\%$ (SD 1.25), compared with $20.25\%$ (SD 1.68)
for the hybrid PINN. The hybrid outperformed Random
Forest in 36 of the 100 draws. The full benchmark is
therefore considered the reference evaluation, whereas
the pilot is reported only to document the procedure.

The mean paired difference in FIT over the full
benchmark is
\begin{equation}\label{eq:benchmark_delta}
\overline\Delta=\frac1{100}\sum_{b=1}^{100}
 (\operatorname{FIT}^{\mathrm{hybrid}}_b-\operatorname{FIT}^{\mathrm{RF}}_b)
 \simeq-0.53\ \text{points},
\end{equation}
after rounding. The two models are thus of comparable predictive accuracy on
this noisy, zero-inflated target. Marginal SDs and win counts
do not give the variance of paired differences, and overlapping partitions are
not independent replicates. No significance claim or confidence interval
follows from these aggregates.

Beyond this aggregate score, the hybrid overfits markedly less than the Random
Forest. Averaged over the one hundred draws, its train-to-validation FIT gap is
$12.3$ points ($32.5\to20.2$), against $33.9$ for the Random Forest
($54.7\to20.8$); the physical constraint thus acts as an effective regularizer.
Together with the interpretable coefficients of Section~\ref{sec:params}, this
leads us to read the comparison not as a predictive victory but as evidence that
a physically constrained, interpretable model can match a strong purely
statistical baseline on raw-count prediction.

\subsection{Interpretation, Limitations, and Reproducibility}
\label{sec:discussion_combined}\label{sec:limitations_combined}
Our two experiments serve distinct goals: the field experiment reconstructs a
denoised density field and estimates the model coefficients, whereas the count
experiment predicts row-count observations through an adaptive observation
model. Field agreement, count prediction, residual magnitude, and parameter
identifiability are therefore separate properties, and we assess them
separately. In particular, the predictive advantage of the hybrid over the
Random Forest cannot be attributed to the PDE alone: it may arise from the GLM
offset, the observation network, the habitat and initial-state maps, the
physical regularization, or their interaction. Isolating the contribution of the
PDE would require an ablation that removes only the residual penalty while
keeping the inputs, initialization, sampling, remaining losses, and selection
procedure fixed. We leave this controlled ablation to future work.

The weight of the PDE residual controls a trade-off between fitting the
observations and satisfying the assumed dynamics. Increasing it need not improve
the validation FIT monotonically, since the equation, its coefficients, the
approximate boundary treatment, and the observation model are all imperfect, and
observation noise precludes a vanishing count loss. For the same reason, the
learned gate should not be read as a causal measure of the value of physics: the
latent state it weights is itself informed by the observations. A high predictive
FIT is thus not, by itself, evidence that the jointly estimated coefficients are
ecologically identifiable.

A further limitation concerns the provenance of the inputs. The denoised
reference field, the habitat index, and the initial state derive from a common
upstream source. Although the GLM offset and the observation head are fitted on
training rows only, we cannot rule out that the supplied maps encode information
from the validation counts. The comparison is therefore conditional on these
maps, and we do not claim complete separation between training and validation
information. Establishing it would require either independently constructed maps
or a training-only reconstruction of every response-derived input.

\section{Conclusion and Perspectives}\label{sec:conclusion}
We developed a habitat-modulated population model and analyzed the
well-posedness, positivity, boundedness, stability, and long-term behavior of
its weak solutions under the stated assumptions. Its reaction--diffusion
specialization provides the latent dynamical structure for two complementary
PINN experiments: reconstruction of a denoised population field with coefficient
estimation, and prediction of raw counts through an adaptive observation model.

In the field-based experiment, the reconstruction reaches $R^2=0.716$ under a
disjoint train/validation partition with selection among five random seeds, over
a denoised reference that now spans the full 2002--2024 window.
This figure measures agreement with a supplied reference field and carries the
evaluation limitations described above. The diffusion-misfit profile favors
small diffusion in the explored range, indicating weak practical constraint on
that parameter, rather than a calibrated statistical upper bound. The recovered
habitat responses provide model-based ecological summaries, whose interpretation
depends on the supplied reference and habitat information.

For raw-count prediction, the adaptive-gated hybrid PINN attains a mean
validation FIT of $20.25\%$ over the full one hundred benchmark 70/30 draws,
compared with $20.77\%$ for the Random Forest (mean paired difference $-0.53$
points, the hybrid ahead on $36$ draws). The two models are of comparable
predictive accuracy, but the hybrid overfits markedly less (train-to-validation
FIT gap $12.3$ versus $33.9$ points) and yields interpretable coefficients that
the black-box baseline does not provide. This result motivates further
evaluation of the observation-model extension; it does not replace the
field-based inverse study or prove that stronger PDE regularization necessarily
improves predictions.

The next evaluation should establish the provenance or training-only
construction of the habitat and initial-state maps, use appropriately separated
model selection, retain paired predictions for all 100 benchmark draws, and
include a controlled PDE ablation. Independent movement observations would
strengthen inference on transport, while spatial and future-year holdouts would
test applications beyond random-record prediction. Parameter uncertainty and
climate or land-use scenarios remain necessary steps toward a validated
ecological forecasting tool.

\section*{Code availability}
The code reproducing the experiments of this paper is publicly available at:

\hspace*{-0.6cm}\url{https://github.com/FARKANE/yellowhammer-pinn}. 

The data are distributed
with the Yellowhammer benchmark:

\hspace*{-0.6cm}(\url{https://github.com/lias-laboratory/yellowhammer-benchmark}).
\bibliographystyle{cas-model2-names}
\bibliography{ref.bib}

\end{document}